\documentclass[a4paper,11pt]{article}
\pdfoutput=1 
\usepackage{jheppub} 
\usepackage{hyperref}
\usepackage{booktabs}
\usepackage[T1]{fontenc} 
\usepackage{siunitx} 
\usepackage{graphicx}%
\usepackage[dvipsnames]{xcolor}
\usepackage{dcolumn}
\usepackage{bm}
\usepackage[normalem]{ulem}
\usepackage{braket} 
\usepackage{amsmath}
\usepackage[bb=boondox]{mathalfa} 

\usepackage{cancel}
\usepackage{wasysym} 
\usepackage{slashed}
\usepackage{multicol}
\usepackage[capitalise]{cleveref}
\usepackage{mathtools} 
\usepackage{bbm} 

\newcommand{\crossbox}{\scalebox{0.7}{$\XBox$}}

\counterwithin*{equation}{section}
\allowdisplaybreaks

\newcommand{\nnl}{\nonumber \\}

\newcommand{\cO}{\mathcal{O}}

\newcommand{\cM}{{\mathcal M}}

\newcommand{\mpl}{M_{\rm Pl}}

\newcommand{\re}{{\mathrm{Re}} \,}
\newcommand{\im}{{\mathrm{Im}} \,}
\newcommand{\tr}{\mathrm T \mathrm r}

\newcommand{\hc}{\rm h.c.}

\usepackage{etoolbox,siunitx}
\robustify\bfseries

\usepackage{subcaption}

\begin{document}

\title{
Lensing from amplitudes beyond GR
}

\author{Adam Falkowski}
\author{and Niccol\`{o} Feci}

\affiliation{Universit\'{e} Paris-Saclay, CNRS/IN2P3, IJCLab, 91405 Orsay, France}

\emailAdd{
adam.falkowski@ijclab.in2p3.fr,
niccolo.feci@ijclab.in2p3.fr
}

\abstract{
We employ on-shell amplitude techniques to study gravitational lensing of massless waves, focusing on effects beyond general relativity.  
Massless particles of spin $J=0,1/2,1,3/2,2$ are scattered by a heavy spinless source in the presence of higher-dimensional effective operators modifying gravitational interactions. 
The classical limit of the scattering amplitudes is calculated through one-loop order so as to extract the corresponding matrix-valued gravitational potential, including corrections beyond the eikonal approximation. 
The potential is used to study gravitational lensing in the wave-optics and geometric-optics regimes.  
The most striking effect of these operators is their contributions to helicity-violating transitions for photons and gravitons, which affect lensing-induced polarization mixing and associated  polarization-dependent time delays. 
We derive analytic expressions for the time delays in the geometric-optics limit, as well as for perturbative corrections to the wave-optics amplification matrix. 
Our work provides a connection between higher-dimensional gravitational interactions and potentially observable lensing signatures.
}
\maketitle

\section{Introduction} 
\label{sec:INT}

Modern astronomy offers a rich observational window into the universe. Electromagnetic signals are routinely observed across a broad spectrum, from radio waves to high-energy gamma rays. More recently, advances in neutrino and gravitational-wave astronomy have opened new avenues for exploring astrophysical phenomena. 
An additional layer of information comes from gravitational lensing. 
This is a well-established tool in conventional astronomy, which is also becoming relevant in gravitational wave research. 
Indeed, signatures of gravitational lensing are being searched for by the LIGO–Virgo–KAGRA collaboration~\cite{LIGOScientific:2023bwz,LIGOScientific:2025cwb}. Furthermore, future experiments such as the Einstein Telescope are expected to observe hundreds of lensed events~\cite{ET:2025xjr}.
Such observations not only improve our understanding of conventional astrophysics, but also offer new ways to probe fundamental physics. 
In particular, departures from general relativity (GR) are a fascinating target of lensing studies.   
 
In parallel with the observational progress, quantum field theory (QFT) methods are playing an increasingly important role in the computation of classical phenomena. 
Although the link between QFT amplitudes and classical gravity has a long history~\cite{Iwasaki:1971vb,Donoghue:1994dn}, this research line has been reinvigorated by the advent of modern on-shell amplitude techniques~\cite{Cheung:2018wkq,Kosower:2018adc,DeAngelis:2023lvf}.
This framework has proved very useful for calculating the classical dynamics and gravitational radiation of compact binaries~\cite{Bern:2019nnu,Cristofoli:2021vyo,Caron-Huot:2023ikn,Driesse:2024xad}. 
Amplitude techniques have also been applied to the scattering of electromagnetic and gravitational waves by compact objects~\cite{Brandhuber:2019qpg,AccettulliHuber:2020oou,Bautista:2021wfy,Correia:2024jgr,CarrilloGonzalez:2025gqm,Ivanov:2026icp}, which connects QFT amplitudes to classical wave propagation in curved spacetime.
This latter application is the focus of the present work. 

In this paper we study gravitational lensing,  focusing on effects beyond GR. 
By GR we mean Einstein gravity.
This is the theory of a massless spin $J=2$ graviton described by the Einstein-Hilbert Lagrangian: 
${\cal L} \supset  {\mpl^2 \over 2} \sqrt{-g} R$, 
where $R$ is the Ricci scalar, and the Planck mass is 
$\mpl \equiv {1\over \sqrt{8 \pi G}} \simeq 2.4\times 10^{18}$~GeV. 
In addition, the graviton is minimally coupled to massless particles of spin $J \leq 3/2$. 
{\em Beyond GR}, on the other hand, refers to the
departures from this minimal theory induced by the following higher-dimensional interactions~\cite{Drummond:1979pp,Goroff:1985th,Ruhdorfer:2019qmk}: 
\begin{align}
\label{eq:INT_L-beyondGR}
{\cal L} \supset & \sqrt{-g} R_{\mu\nu\alpha\beta}  \bigg ( {\re C_\gamma \over 2}  F^{\mu\nu}F^{\alpha\beta} 
- {\re C_g \mpl^2 \over 6 }  R^{\alpha\beta \rho \sigma} R_{\rho \sigma}{}^{\mu\nu} \bigg )
\nnl & 
+ \sqrt{-g} \widetilde R_{\mu\nu\alpha\beta}  \bigg ( {\im C_\gamma \over 2}  F^{\mu\nu}F^{\alpha\beta} 
- {\im C_g \mpl^2 \over 6 }  R^{\alpha\beta \rho \sigma} R_{\rho \sigma}{}^{\mu\nu} \bigg )
,  \end{align}
where $F_{\mu\nu}$ is the photon field strength,  $R_{\mu\nu\alpha\beta}$ is the Riemann tensor, 
$\widetilde R_{\mu\nu\alpha\beta}
=\frac12\epsilon_{\mu\nu}{}^{\rho\sigma}
R_{\rho\sigma\alpha\beta}$. 
These interactions modify the cubic coupling of the graviton to photons and itself. 
The Wilson coefficients $C_\gamma$ and $C_g$ set the strength of non-standard interactions, introducing new distance scales 
$l_\gamma \equiv |C_\gamma|^{1/2}$ and 
$l_g \equiv |C_g|^{1/4}$ into this effective field theory (EFT) of gravity. 

Using on-shell techniques, we calculate the gravitational long-range potential between a massless particle 
$X = \phi,\psi,\gamma,\Psi,g$ (scalar, neutrino, photon, gravitino, graviton) and a massive spin-0 particle $\Phi$ in the presence of interactions in \cref{eq:INT_L-beyondGR}.
To this end, we first calculate the on-shell scattering amplitude for the $X \Phi \to X \Phi$ process.
In the classical, long-distance limit, this corresponds to the gravitational scattering of spin-$J$ waves by a heavy, nonspinning source, described by the Schwarzschild  geometry in the GR limit.

The calculation is performed at tree and one-loop level using the spinor-helicity formalism and exploiting locality, factorization, and unitarity. 
This allows one to reconstruct the relevant amplitudes from three-particle on-shell amplitudes as building blocks~\cite{Arkani-Hamed:2017jhn} (up to terms analytic in the momentum transfer, which correspond to contact interactions).  
Subsequently, the amplitude is translated into a potential defined via the Lippmann-Schwinger equation, following the procedure defined in Ref.~\cite{Correia:2024jgr}. 
This step removes the iterations of lower-order potentials in the amplitude, leading to a Hermitian potential (at the order considered). 
One advantage of the on-shell approach is that the potential can be calculated without knowledge of solutions of (modified) Einstein equations in the presence of the higher-dimensional operators \cref{eq:INT_L-beyondGR}.

Given the long-range potential, we compute lensing observables using the diffraction integral in the thin-lens approximation. 
There are several ways in which the interactions in  \cref{eq:INT_L-beyondGR} affect lensing observables. 
Of particular interest are their contributions to the helicity-violating amplification factor. 
For $J=1$ the effect is proportional to $C_\gamma$ and vanishes in the GR limit, while for $J=2$ the effects of $C_g$ add to helicity violation already present in GR~\cite{Dolan:2007ut}. 
Overall, helicity violation leads to different arrival times for the polarization eigenstates associated with the same lensed image. 
We estimate the prospective sensitivity to $C_\gamma$ and $C_g$, using current and anticipated experimental capabilities for resolving small time delays between polarization components.

The paper is organized as follows. 
In \cref{sec:FORM} we review the formalism to connect amplitudes and potentials via the Lippmann-Schwinger equation. 
In \cref{sec:POT} we calculate the amplitude for the $X \Phi \to X \Phi$ process through one loop, and extract the long-range potential between $X$ and $\Phi$. 
In \cref{sec:LENS} we feed that potential to the diffraction integral, and calculate the dependence of the lensing signal amplification on the parameters in \cref{eq:INT_L-beyondGR}. 
We conclude in \cref{sec:CON} and discuss future directions. 
Some more technical material regarding the master integrals and iteration terms is relegated to \cref{app:MATH,app:ITER}. 

\vspace{1cm} 

We briefly summarize our conventions. 
We use the natural units $\hbar = c = 1$.
The Minkowski metric is written in the mostly minus signature: $\eta_{\mu \nu} = {\rm diag} (1,-1,-1,-1)$.  
Bold notation denotes spatial (three- and two-dimensional) vectors: 
$\boldsymbol{x} \equiv \vec{x}$. 
$\cM[1 \dots n]$ denotes the amplitude in the all-incoming convention; we use the notation 
$\cM[1 \dots \alpha \to (-\alpha-1) \dots (-n) ]$ for amplitudes continued to outgoing kinematics for specified particles. 
For 4-point amplitudes we define 
$s,t,u = (p_1 + p_{2,3,4})^2$. 
For helicity spinors, we use the conventions of Ref.~\cite{Dreiner:2008tw}, plus the usual shorthand notation: 
$\lambda_p^\alpha \equiv |p\rangle$, 
$\tilde \lambda_p^{\dot \alpha} \equiv |p]$  
for massless 2-component spinors, $\alpha=1,2$. 
The spinor contractions are defined as 
$\langle k l \rangle \equiv
\lambda_k^\alpha \lambda_{l\alpha}$,
$[ k l ]\equiv
\tilde \lambda_{k\dot \alpha} \tilde \lambda_l^{\dot \alpha}$, 
$\langle k | p | l ] \equiv
\lambda_k^\alpha [p \sigma]_{\alpha \dot \beta} \tilde \lambda_l^{\dot \beta}$, 
$[k | p | l \rangle \equiv
\tilde \lambda_{k\dot \alpha} [p \bar \sigma]^{\dot \alpha \beta} \lambda_{l\beta}$, with  $\sigma^\mu \equiv (1,\vec{\sigma})$, $\bar \sigma^\mu \equiv (1,-\vec{\sigma})$.
The sign convention for the totally antisymmetric Levi-Civita tensor is $\epsilon^{0123} = 1$. 
We use the solar mass $M_\odot = 2 \cdot 10^{30}$~kg, and the astronomical unit AU$\,\simeq 1.5\cdot 10^{8}$~km.

\section{Review of formalism} 
\label{sec:FORM}

We review the relation between the potential and on-shell scattering amplitudes, following closely the presentation in Ref.~\cite{Correia:2024jgr}.
In this paper we restrict to interactions between a massless particle of spin $J \leq 2$ and a massive spinless  particle of mass $M$. 
We consider the on-shell scattering amplitude 
$\cM[1^h 2 \to (-3)^{h'} (-4)] \equiv \cM^{h}_{h'}$, where $h$ ($h'$) is the helicity of the incoming (outgoing) massless particle, taking values $\pm J$. 
For $J=0$, the helicity labels are omitted.
The amplitude is evaluated in the following centre-of-mass kinematics: 
 \begin{align}  
 \label{eq:FORM_kinematics} 
p_1 =  \big (\omega,   \boldsymbol{p} \big ) 
, \quad 
p_2 =   \big(\sqrt{M^2 +  \omega^2 },  - \boldsymbol{p}  \big)  
, \quad 
p_3 =  
-\big  (\omega,      \boldsymbol{p}'  \big ) 
, \quad   
p_4 =  
- \big  ( \sqrt{M^2 +  \omega^2  } , - \boldsymbol{p}'   \big ) 
 ,    \end{align}       
 where $ \boldsymbol{p}'   \equiv \boldsymbol{p} + \boldsymbol{q}$ and $\boldsymbol{q}$ is the spatial momentum transfer. 
We use the all-incoming notation for momenta $p_i$,  while the physical momenta of outgoing particles  are  $k_3 = -p_3$, $k_4 = -p_4$.  
The on-shell conditions fix 
  $| \boldsymbol{p}|= | \boldsymbol{p}'|  = \omega$,  
which implies $2 \boldsymbol{p} \boldsymbol{q} = -  \boldsymbol{q}^2$. 
In the physical region, 
$|\boldsymbol{q}| \in [0, 2\omega]$, 
where the lower (upper) limit corresponds to forward (backward) scattering. 
In this paper we  are interested in the following parametric limit: 
 \begin{align}  
 \label{eq:FORM_BornRegime}
M \gg \mpl
, \qquad 
\omega \ll \mpl 
, \qquad 
|\boldsymbol{q}| R_s  \ll 1
,  \end{align}   
where $R_s \equiv {M \over 4 \pi \mpl^2}$ is the Schwarzschild radius of the massive scatterer. 
The first inequality ensures that the Schwarzschild radius is much larger than the Planck length, allowing the massive scatterer to be treated as a classical gravitational source.
The second implies that the wavelength associated with the massless particle is much larger than the Planck length.  
Note that $\omega \ll M$ and $|\boldsymbol q| \ll \mpl$   as a consequence. 
Importantly, $|\boldsymbol q|$ need not be much smaller than $\omega$.\footnote{Notice, however, that when $\omega R_s\gg 1$, the last  condition in \cref{eq:FORM_BornRegime} restricts the allowed momentum transfers to $|\boldsymbol q|\ll\omega$. 
Therefore, momentum transfers of order $\omega$ are permitted only when $\omega R_s \ll 1$.}
Such a kinematic configuration is referred to as the {\em Born regime} in Ref.~\cite{Correia:2024jgr}.
In this paper we will calculate the amplitudes in the  classical Born regime, 
which in practice implies retaining, at each loop level, only the leading terms in the 
$\omega/M$ and $|\boldsymbol{q}|/M$ expansion.  
The subleading corrections in the $1/M$ expansion are deemed quantum\footnote{%
More precisely, they are not resolvable as they cannot dominate over quantum uncertainty of the scattering observables~\cite{Bellazzini:2022wzv}.} and will be neglected throughout. 
In particular, we approximate 
$\sqrt{s} \simeq M$, $s - M^2 \simeq 2 M \omega$.

We will also use the following expressions for the spinor bilinears in the Born regime
     \begin{align}  
  \label{eq:FORM_SpinorContraction-Born}
&\qquad \,\,\quad \langle 13 \rangle  =    
{q_-  \over 
 \sqrt{1 -  {\boldsymbol{q}^2 \over 4 \omega^2} }  }
, \qquad  
 [13 ]  =   
 {q_+  \over 
 \sqrt{1 -  {\boldsymbol{q}^2 \over 4 \omega^2} } } 
 , \nnl  
 &\langle 1| p_2 | 3] \simeq  
  2 M \omega   \sqrt { 1 -  { \boldsymbol{q}^2 \over 4 \omega^2} } 
, \qquad  
 [ 1| p_2 | 3 \rangle \simeq
 -  2 M \omega   \sqrt { 1 -  { \boldsymbol{q}^2 \over 4 \omega^2} }  
,  \end{align}
where $q_\pm = q_x \pm i q_y$ in the frame where $\boldsymbol{p} = (0,0,\omega)$.\footnote{%
Note that 
$|\langle13\rangle|=|[13]|=|\boldsymbol q|$, thus they are regular at $\boldsymbol{q}^2 = 4 \omega^2$ in spite of the apparent singularity in \cref{eq:FORM_SpinorContraction-Born}.}    
In the {\em eikonal limit} (see in particular~\cite{DiVecchia:2023frv} for a review), one additionally assumes 
$|\boldsymbol{q}| \ll \omega$ and retains only the leading term in the $|\boldsymbol{q}|/\omega$ expansion. 
We will, however, retain beyond-eikonal corrections, systematically expanding in 
$\boldsymbol q^2/\omega^2$. 

Given the amplitude in this kinematics,  the momentum-space potential $V$ is defined via the Lippmann-Schwinger equation~\cite{Lippmann:1950zz}: 
   \begin{align}   
   \label{eq:FORM_LippmannSchwinger}
 \cM^{h}_{h'} 
   = V^{h}_{\ h'}(  \boldsymbol{p},  \boldsymbol{p}')  
   + (-)^{2J} \sum_{a} \int {d^d  \boldsymbol{l} \over (2 \pi)^d}  
   G (  \boldsymbol{p},  \boldsymbol{l})   
   \cM^{h}_{a}(  \boldsymbol{p},  \boldsymbol{l}) 
   V^{a}_{\ h'}(  \boldsymbol{l},  \boldsymbol{p}') 
,     \end{align}   
where 
$G (\boldsymbol{p},  \boldsymbol{l}) =  
    {1 \over 2 \sqrt{s} (\boldsymbol{l}^2
    -  \boldsymbol{p}^2  - i 0) } $ 
is the Green's function. 
The integral is over the spatial momentum  $\boldsymbol{l}$, with $d= 3-2 \epsilon$ introduced for regularization purposes. 
Hermiticity implies the relation
$V^{h}_{\ h'}(  \boldsymbol{p},  \boldsymbol{p}')^*    = 
V^{h'}_{\ h}( \boldsymbol{p}',  \boldsymbol{p})$.  

We will calculate the scattering amplitude in a loop expansion through one loop: 
$\cM^{h}_{h'} = \cM^{(0)}{}^{h}_{h'} + \cM^{(1)}{}^{h}_{h'}  + \dots$. 
In the classical limit of gravitational theories this corresponds to expansion in powers of 
${M |\boldsymbol{q}| \over \mpl^2} \sim q R_s$. 
We introduce the analogous loop expansion of the potential: 
$V^{h}_{h'} = V^{(0)}{}^{h}_{h'} + V^{(1)}{}^{h}_{h'}  + \dots$.  
Given \cref{eq:FORM_LippmannSchwinger},  each order $V^{(n)}$ is linked to the loop-expanded amplitude as 
   \begin{align}   
V^{(n)}{}^{h}_{h'}(  \boldsymbol{p},  \boldsymbol{p}') &=  
\cM^{(n)}{}^{h}_{h'}   - {\cal I}^{(n)}{}^{h}_{h'}  
, \end{align} 
where the so-called iteration term~\cite{Cheung:2018wkq} vanishes at tree level ($n=0$), while at  one loop it takes the form  
\begin{align}
\label{eq:FORM_IterationTerm}
{\cal I}^{(1)}{}^{h}_{h'} & =    
{(-)^{2J} \over 2M } \sum_{a} \int {d^d  \boldsymbol{l} \over (2 \pi)^d}    
{ V^{(0)}{}^{h}_{a}(  \boldsymbol{p},  \boldsymbol{l}) V^{(0)}{}^{a}_{h'}(  \boldsymbol{l},  \boldsymbol{p}') 
\over \boldsymbol{l}^2    -  \boldsymbol{p}^2 - i 0 }
.    \end{align}  
Our prescription for the off-shell continuation of the tree-level potential entering the iteration term will be discussed in \cref{sec:POT}.

The position-space potential $U(\boldsymbol{x})$ is defined via the Fourier transform: 
\begin{align}    
\label{eq:FORM_UofX-Fourier}
 U (\boldsymbol{x})  = & 
 - {1 \over 2 M }  \int {d^3 \boldsymbol{q} \over (2\pi)^3}  
 e^{i \boldsymbol{q} \boldsymbol{x} } 
V(  \boldsymbol{p},  \boldsymbol{p}')  
. \end{align} 
In position space the loop expansion becomes the post-Minkowskian (PM) expansion in powers of 
$R_s/|\boldsymbol{x}|$.  
The eikonal limit corresponds to $\lambda/|\boldsymbol{x}| \ll 1$, where $\lambda \sim \omega^{-1}$ is the wavelength of the massless particle.

Finally,  we introduce the  wave function 
$\Psi( \boldsymbol{x})$ satisfying the Schrödinger-type  equation: 
\begin{align}   
\label{eq:FORM_Schrodinger}
\bigg [ 
(\nabla^2_{\boldsymbol{x}} + \omega^2)\mathbbm{1} 
- U( \boldsymbol{x}) \bigg ]  \Psi( \boldsymbol{x})
= 0 
 . \end{align}    
This can equivalently be recast in integral form as 
$\Psi( \boldsymbol{x}) =    
 \Psi^{(0)} ( \boldsymbol{x})
  + \int d^3  \boldsymbol{y} G( \boldsymbol{x},  \boldsymbol{y})  U( \boldsymbol{y})   \Psi( \boldsymbol{y})$, 
where $\Psi^{(0)} ( \boldsymbol{x})$ satisfies the homogeneous equation 
$(\nabla^2_{\boldsymbol{x}} + \omega^2)  \Psi^{(0)}( \boldsymbol{x})  = 0$, and 
$G( \boldsymbol{x},  \boldsymbol{y}) $ is the outgoing Green's function in position space:
$G(  \boldsymbol{x},   \boldsymbol{y} ) \simeq 
 - 2 M    \int { d^d \boldsymbol{l} \over (2 \pi)^d} e^{i \boldsymbol{l} (\boldsymbol{x}-\boldsymbol{y})} G(\boldsymbol{p},\boldsymbol{l})$. 
 For $J>0$, $U(\boldsymbol x)$ is a $2\times 2$ matrix in helicity space,  and then $\Psi(\boldsymbol x)$ is a 2-component wavefunction.
\cref{eq:FORM_Schrodinger} has the same form as the equations used to describe wave propagation near massive sources in GR.

\section{Gravitational potentials beyond GR} 
\label{sec:POT}

In this section we summarize the calculation of the tree-level and one-loop long-range gravitational potentials
between a massless particle and a massive spinless particle in the presence of non-minimal gravitational couplings beyond GR.
The relevant scattering amplitudes are calculated using on-shell methods, exploiting Poincar\'{e} invariance, unitarity, locality, and spinor-helicity techniques. 

We start from the on-shell three-particle amplitudes describing gravitational interactions. 
The minimal gravitational interactions of a massless particle are described by~\cite{Arkani-Hamed:2017jhn} 
\begin{align} 
\label{eq:POT_MhXX-minimal}
  \cM[1_g^- 2_X^- 3_X^+] = & 
  -  {\langle 12 \rangle^{2+2J}  \langle 13 \rangle^{2-2J} \over  \mpl \langle 23 \rangle^2 } 
, \qquad  
 \cM[1_g^+ 2_X^+ 3_X^-] = 
   -   {  [12]^{2+2J} [13]^{2-2J} \over  \mpl [23]^2 } 
,  \end{align}  
where $J$ is the spin of $X = \phi,\psi,\gamma,\Psi,g$ for   a real massless scalar, spin-1/2 Majorana fermion, photon, Majorana gravitino, and graviton. 
Here and in all of the following, for a massless spin-$J$ particle the $\pm$ superscript refers to $\pm J$ helicity (for the scalar the helicity label is moot).  
In this paper we also consider non-minimal gravitational interactions for the massless particles with 
$J = 1,2$. 
In the on-shell formalism, these appear as same-helicity 3-particle amplitudes: 
\begin{align} 
\label{eq:POT_MhXX-nonminimal}
 \cM[1_g^- 2_X^- 3_X^-] =  
 -  { C_X \over  \mpl} 
 \langle 1 2 \rangle^2 \langle 1 3 \rangle^2  
 \langle 2 3 \rangle^{2J-2}
 , \qquad
  \cM[1_g^+ 2_X^+ 3_X^+] =  
 -  {C_X^*  \over  \mpl} 
 [ 1 2]^2 [ 1 3 ]^2 [2 3]^{2J-2}
,   \end{align} 
where $C_X$ is a parameter with dimension 
$[C_X]= {\rm mass}^{-2J}$.
These parameters can be identified with the coefficients of higher-dimensional operators in \cref{eq:INT_L-beyondGR}.
For $J = 0,1/2,3/2$ we define $C_\phi = C_\psi = C_\Psi = 0$.\footnote{For $J=3/2$ \cref{eq:POT_MhXX-nonminimal} leads to a local 3-particle amplitude, 
corresponding to the Lagrangian operators 
${\cal L} \supset 
 2 \re C_\Psi \sqrt{-g} R_{\mu\nu\alpha\beta}  D_\mu \Psi_\nu  D_\alpha \Psi_\beta  + \hc$. 
 However, this operator breaks supersymmetry, which is a necessary ingredient for a consistent theory with a massless gravitino. 
}
In the following, we retain terms linear in the non-minimal couplings $C_X$, ignoring all $\cO(C_X^2)$ contributions to the amplitudes. 

Finally, a massive scalar $\Phi$ interacts with the graviton as  
\begin{align}
\label{eq:POT_MhPhiPih}
\cM[1_g^- 2_\Phi 3_\Phi] = &
  -  { \langle 1 |  p_2 | \zeta]^2 
  \over \mpl [1 \zeta ]^2 } 
, \qquad   
\cM[1_g^+ 2_\Phi 3_\Phi] = 
  -  { [1 |  p_2 | \zeta \rangle^2 
  \over \mpl  \langle 1 \zeta \rangle ^2 } 
,  \end{align} 
where $\zeta$ is an arbitrary reference spinor. 

\cref{eq:POT_MhXX-minimal,eq:POT_MhXX-nonminimal,eq:POT_MhPhiPih} together with unitarity and locality determine the tree-level amplitude 
$\cM^{(0)}[1_X^h 2_\Phi 3_X^{-h'} 4_\Phi ]$ up to contact terms.  
We get
 \begin{align} 
 \label{eq:POT_M0-spinor} 
\cM^{(0)}[1_X^- 2_\Phi \to (-3)_X^- (-4)_\Phi ]  = & 
 -    {  \langle 1| p_2 | 3 ]^{2J}  (s-M^2)^{2-2J} \over 
    \mpl^2 t }     + \dots 
, \nnl 
  \cM^{(0)}[1_X^+ 2_\Phi  \to (-3)_X^+ (-4)_\Phi  ]      =  & 
          -   {  \langle 3 | p_2 | 1 ]^{2J}  (u-M^2)^{2-2J} \over 
    \mpl^2  t }     + \dots 
 , \nnl   
 \cM^{(0)}[1_X^- 2_\Phi  \to (-3)_X^+ (-4)_\Phi ]  = &  
    -   {   \langle 1 3 \rangle^{2J}  \over  \mpl^2  t } 
    \bigg [ {\delta_{J2} M^4 \over (s-M^2)^2 } +  C_X (s - M^2)^2   \bigg ]    + \dots 
     , \nnl   
    \cM^{(0)}[1_X^+ 2_\Phi  \to (-3)_X^- (-4)_\Phi  ]  = & 
     -  {   [ 1 3 ]^{2J}    \over  \mpl^2 t  } 
         \bigg [ {\delta_{J2} M^4 \over (s-M^2)^2 } +  C_X^*  (s - M^2)^2   \bigg ]      + \dots   
,   \end{align} 
 where the dots denote terms regular at $t \to 0$. 
 Note that only for $J=2$ the helicity breaking amplitudes are non-zero for minimal coupling. 
Evaluating it for the kinematics in \cref{eq:FORM_kinematics} and dropping terms analytic at 
$\boldsymbol{q}^2 \to 0$ we obtain the tree-level potential for $J>0$: 
  \begin{align}  
\label{eq:POT_V0}
V^{(0)}( \boldsymbol{p},  \boldsymbol{p}') =  
    { 4 M^2 \omega^2  \over 
    \mpl^2 \boldsymbol{q}^2  }  
\begin{pmatrix}
1 &  q_-^{2J}   
\big [ { \delta_{J2}   \over  16 \omega ^4 }  +   C_X \big ]
\\ 
  q_+^{2J} \big [ { \delta_{J2}   \over  16 \omega ^4 }  +   C_X^* \big ]  &  1 
\end{pmatrix}
.  \end{align}   
For $J=0$ the matrix in the helicity space should be replaced with just the diagonal entry.

We move to the one-loop contributions.  
As we target the long-range potential, we are primarily interested in non-analytic terms in the Mandelstam invariant $t$. 
These are encoded in the discontinuity~\cite{Bjerrum-Bohr:2016hpa}
  \begin{align}   
D_t^{hh'} \equiv {\rm Disc}_t \cM^{(1)}[1_X^{h} 2_\Phi 3_X^{-h'} 4_\Phi]
\equiv    \cM^{(1)}[1_X^{h} 2_\Phi 3_X^{-h'} 4_\Phi](t+ i \epsilon) 
-  \cM^{(1)}[1_X^{h} 2_\Phi 3_X^{-h'} 4_\Phi](t-  i \epsilon) 
.   \end{align} 
The discontinuity is related by unitarity to the tree-level gravi-Compton amplitudes as 
  \begin{align}    
D_t^{hh'}     =  
{ i\over 2 !}  \sum_{h_x,h_y}\int d \Pi_{xy} 
\cM^{(0)}[1_X^{h} 3_X^{-h'} (-x)_g^{-h_x}  (-y)_g^{-h_y} ] 
\cM^{(0)}[2_\Phi  4_\Phi x_g^{h_x} y_g^{h_y} ]
 ,  \end{align} 
where $d \Pi_{xy} $ is the 2-body phase space element of the intermediate gravitons with momenta $p_x$ and $p_y$, and the symmetry factor in front is a consequence of  indistinguishability of the two gravitons. 
The gravi-Compton amplitudes of the massless particle $X$ are given by 
\begin{align}  
\label{eq:POT_Mcompton-mostlySame}
\cM^{(0)}[1_X^- 2_X^+ 3_g^- 4_g^+] &=  
   {\langle 13 \rangle^{2J}   [24]^{2J}           \langle 3 | p_1 | 4]^{4-2J}     \over  \mpl^2 s t  u}  
   + \dots 
   , \nnl 
   \cM^{(0)}[1_X^- 2_X^- 3_g^- 4_g^+] &=  
C_X 
{     \langle 12 \rangle^{2J-2} \langle 1 3\rangle^2  \langle 23 \rangle^2    [4| p_1 p_2| 4]^2   
 \over   \mpl^2  s t u } 
    + \dots 
, \nnl    
 \cM^{(0)}[1_X^- 2_X^+ 3_g^- 4_g^-] &= 
     C_g  { (-)^J  t^{1-J}  u^{1-J} 
      \langle 34 \rangle^4     \langle 1| p_3 | 2]^{2J} 
      \over  \mpl^2 s } 
 +  \dots  ,      \qquad  J \in {\rm integer}   
,    \end{align} 
up to $\cO(C_X^2)$ effects, and with the understanding that $C_\phi = C_\psi = C_\Psi = 0$. 
For $J=1/2$, the last amplitude becomes 
$\cM^{(0)}[1_\psi^- 2_\psi^+ 3_g^- 4_g^-] = 
 { C_g (t- u) \over 2  \mpl^2 s } 
 \langle 34 \rangle^4     \langle 1| p_3 | 2]  +  \dots$, 
 while for $J=3/2$ one needs $C_g = 0$ as otherwise one cannot construct $\cM^{(0)}[1_\Psi^- 2_\Psi^+ 3_g^- 4_g^-]$ consistent with unitary factorization.\footnote{%
 In other words, $C_g \neq 0$ is incompatible with unbroken supersymmetry~\cite{Grisaru:1976nn}.}
The dots denote contributions from higher-dimensional contact interactions, which we neglect.
Moreover, for $J=1$ and $J=2$ non-minimal coupling implies  the same-helicity amplitudes, 
\begin{align}  
\label{eq:POT_Mcompton-Same}
\cM^{(0)}[1_\gamma^- 2_\gamma^- 3_g^- 4_g^-] &=   
 {C_\gamma \over \mpl^2}  { \langle 12 \rangle^2   \langle 34 \rangle^4  \over s }     + \dots  
, \nnl 
\cM^{(0)}[1_g^- 2_g^- 3_g^- 4_g^-] &=  
      - {10 C_g     \over  \mpl^2 s     }
\langle 1 2 \rangle^2      \langle 34  \rangle^2      \langle 13 \rangle    \langle 24  \rangle    \langle 14 \rangle    \langle 23  \rangle 
    + \dots 
.  \end{align} 
Finally, for a massive scalar the gravi-Compton amplitudes read 
\begin{align}   
\label{eq:POT_Mcompton-Massive}
 \cM^{(0)}[1_\Phi 2_\Phi 3_g^- 4_g^+ ] &= 
   { \langle 3 |p_1 |  4]^4  \over \mpl^2 s  (t-M^2) (u-M^2)  }
  , \nnl 
 \cM^{(0)}[1_\Phi  2_\Phi 3_g^- 4_g^-]  &= 
  { M^4 \langle 34 \rangle^4 \over \mpl^2 s (t-M^2) (u-M^2)  } 
.  \end{align} 
The remaining non-zero gravi-Compton amplitudes can be obtained from \cref{eq:POT_Mcompton-mostlySame,eq:POT_Mcompton-Same,eq:POT_Mcompton-Massive} by Bose/Fermi symmetry, as well as  complex conjugation and crossing. 
Those that cannot be obtained in this way vanish up to contact terms.

At the $C_X$ order considered here,  the one-loop $t$-channel cuts are 
 \begin{align} 
 D_t^{--}     = \, & 
    { i (-)^{2J} \over 2  \mpl^4 t^2 }\int { d \Pi_{xy}     \over   p_{1x}  p_{2x} p_{3x}  p_{4x} }
    \bigg \{ 
  \langle 1 | p_x p_2 p_y |3]^{2J}      
   \tr [ p_1\sigma   p_y \bar \sigma  p_2 \sigma p_x \bar \sigma ]^{4-2J}
     + (x \leftrightarrow y)   
  \nnl & 
 + 2 \re C_g  M^4 t^4  (-)^J p_{1x}^{2-J} p_{3x}^{2-J}  \langle  1| p_x |3 ]^{2J}  
     \bigg \} 
 , \nnl 
D_t^{-+}     =  \,& 
      { i    \langle 13 \rangle^{2J}  \over 2 \mpl^4  t^2 }   \int  {   d \Pi_{xy}     \over   p_{1x} p_{2x} p_{3x} p_{4x}  }   
 \bigg \{       
       \delta_{J2}  M^4  t^4   
 \nnl  &  
+  C_X   \bigg [  \big ( \tr [ p_x \sigma  p_2 \bar \sigma  p_y \sigma p_1 \bar \sigma ]  \big )^4
     + (x \leftrightarrow y)
 +  (9 J - 8) M^4 t^{6-2J}     p_{1x}^J p_{3x}^J    \bigg ]  
 \bigg \}  
,  \end{align}   
where $p_{nm} \equiv 2 p_n p_m$. 
For $J=1/2$,  in the term proportional to $\re C_g$ one should replace 
$ (-)^J p_{1x}^{2-J} p_{3x}^{2-J} \to -(p_{1x}-p_{3x})p_{1x}p_{3x}/2$, 
and for  $J=3/2$ that term should be set to zero. 
 
We evaluate the phase space integrals using techniques similar to those of Ref.~\cite{Alviani:2024sxx}. 
They allow one to recast them as a combination of discontinuities of the scalar integrals: 
 \begin{align}   
 D_t^{h h'} = {\rm Disc}_t \bigg \{ 
 C_\Box^{h h'} I_{\Box}^{st}   +  C_{\crossbox}^{h h'} I_{\Box}^{tu} 
 +  C_\triangleleft^{h h'} I_\triangleleft^t +  C_\triangleright^{h h'} I_\triangleright^t
 + C_\circ^{h h'}  I_\circ^t \bigg \}  
 ,  \end{align}   
where $C_i^{h h'}$ are rational functions of helicity spinors and Mandelstam variables, 
while the  box, triangle, and bubble integrals are defined in \cref{eq:MI_ScalarIntegrals}. 
Given the discontinuity in this form,  we can immediately reproduce the part of the amplitude with non-analytic behavior in the Mandelstam $t$ variable, which is all that is required for calculating the long-range potential.  
We will simply write 
${\cal M}_{hh'}^{(1)} = C_\Box^{h h'} I_{\Box}^{st}   +  C_{\crossbox}^{h h'} I_{\Box}^{tu} 
 +  C_\triangleleft^{h h'} I_\triangleleft^t +  C_\triangleright^{h h'} I_\triangleright^t
 + C_\circ^{h h'} I_\circ^t$, ignoring the analytic part in $t$ in the amplitude. 
 
Here we present the coefficients evaluated in the kinematics of \cref{eq:FORM_kinematics}, at the leading order in the classical Born regime summarized in \cref{eq:FORM_BornRegime}. 
One can show that the bubble ($I_\circ^t$) and the massless triangle ($I_\triangleright^t$) integrals do not contribute in the classical Born regime, 
while the box and cross box coefficients are equal.\footnote{%
Both of these statements hold up to subleading (quantum) corrections suppressed by additional $1/M$ factors.} 
We define 
 \begin{align}   
 C_i^{--} ={}  &  (-)^{2J} {M^4 \langle 1| \sigma^0 |3]^{2J}  \over \mpl^4 (2 \omega)^{2J}}  c_i  
  , \qquad  
 C_i^{++} =   (-)^{2J}  {M^4 [1| \sigma^0 |3 \rangle^{2J}  \over \mpl^4 (2 \omega)^{2J}}  c_i  
 , \nnl 
 &C_i^{-+} =     {M^4  \over \mpl^4} \langle 13 \rangle^{2J} \tilde c_i  
  , \qquad 
 C_i^{+-} =      {M^4 \over \mpl^4} [ 13]^{2J} \tilde c_i^* 
. \end{align}   
Retaining the leading (classical) ${\mathcal O}(M^4)$ terms in the integral coefficients we get
 \begin{align}  
 \label{eq:POT_ci-Born}
{\bf J = 0}: \quad &
c_\Box  = 16 \omega^4
, \qquad 
c_\triangleleft = - 15 \omega^2 \bigg ( 1 - {\boldsymbol{q}^2 \over 60 \omega^2} \bigg ) 
+  \re C_g \omega^2 \boldsymbol{q}^4  \bigg ( 1 + {\boldsymbol{q}^2 \over 4 \omega^2} \bigg )  
, \quad \nnl
&\tilde c_\Box = \tilde c_\triangleleft  = 0
, \nnl 
{\bf J = {1\over 2} }:  \quad & 
c_\Box  =  16  \omega^4 
{1 -   {\boldsymbol{q}^2 \over 8 \omega^2} \over 1 -   {\boldsymbol{q}^2 \over 4 \omega^2} } 
, \qquad  
c_\triangleleft = - 15 \omega^2 
{1 -   {7 \boldsymbol{q}^2 \over 60 \omega^2} \over 1 -   {\boldsymbol{q}^2 \over 4 \omega^2} }
+  \re C_g \omega^2 \boldsymbol{q}^4 
, \quad  \nnl
&\tilde c_\Box = \tilde c_\triangleleft  = 0
, \nnl 
{\bf J = 1}:  \quad & 
c_\Box  =   16 \omega^4 
{1 -   {\boldsymbol{q}^2 \over 4 \omega^2}  +  {\boldsymbol{q}^4 \over 32 \omega^4}  \over 
\Big ( 1 -   {\boldsymbol{q}^2 \over 4 \omega^2} \Big )^2  }
, \qquad  
c_\triangleleft = 
- 15 \omega^2   {1 -   {\boldsymbol{q}^2 \over 6 \omega^2}  +  {\boldsymbol{q}^4 \over 80 \omega^4}  \over 
\Big ( 1 -   {\boldsymbol{q}^2 \over 4 \omega^2} \Big )^2  } +  \re C_g \omega^2 \boldsymbol{q}^4  
, \nnl & 
\tilde c_\Box = 16 C_\gamma \omega^4 
, \qquad 
 \tilde c_\triangleleft  = - 15 C_\gamma \omega^2  \bigg ( 1 - {\boldsymbol{q}^2 \over 12 \omega^2} \bigg ) 
, \nnl 
{\bf J = {3\over 2} }:  \quad & 
c_\Box  =  
 16 \omega^4
{1 -   {3 \boldsymbol{q}^2 \over 8 \omega^2}  +  {3 \boldsymbol{q}^4 \over 32 \omega^4} 
-  { \boldsymbol{q}^6 \over 128 \omega^6 }  \over 
\Big ( 1 -   {\boldsymbol{q}^2 \over 4 \omega^2} \Big )^3  }
, \qquad   
c_\triangleleft =  
- 15 \omega^2  
{1 -   { \boldsymbol{q}^2 \over 6 \omega^2}  +  { \boldsymbol{q}^4 \over 80 \omega^4}   
\over 
\Big ( 1 -   {\boldsymbol{q}^2 \over 4 \omega^2} \Big )^3  }
, \nnl & 
\tilde c_\Box = \tilde c_\triangleleft  = 0
, \nnl 
{\bf J = 2}:  \quad &  
c_\Box  =    {16 \omega^4 \Big ( 1 -   {\boldsymbol{q}^2 \over 4 \omega^2}  +  {\boldsymbol{q}^4 \over 16 \omega^4} \Big )^2  + \re C_g \boldsymbol{q}^8   \over 
\Big ( 1 -   {\boldsymbol{q}^2 \over 4 \omega^2} \Big )^4  }
, \nnl &  
c_\triangleleft =     { -  15 \omega^2 \Big (1+\frac{\boldsymbol{q}^2}{4\omega^2}\Big)\Big(1-\frac{11\boldsymbol{q}^2}{30\omega^2}+\frac{\boldsymbol{q}^4}{16\omega^4}\Big)  
+  \re C_g  \boldsymbol{q}^4 \omega^2  
\Big (1+\frac{\boldsymbol{q}^2}{4\omega^2}\Big)
\Big(1-\frac{5\boldsymbol{q}^2}{2\omega^2}+\frac{\boldsymbol{q}^4}{16\omega^4}\Big)    \over \Big ( 1 -   {\boldsymbol{q}^2 \over 4 \omega^2} \Big )^4  }
, \nnl &  
\tilde c_\Box = 1  +  16 C_g \omega^4 
, \qquad 
 \tilde c_\triangleleft  = - 10 C_g \omega^2  \bigg ( 1 - {3 \boldsymbol{q}^2 \over 20 \omega^2} \bigg ) .
   \end{align}   
   
Given these coefficients, we can construct the amplitudes in the Born regime as  
 \begin{align} 
 \label{eq:POT_M1-Born-spinor}
\cM^{(1)}[1_X^- 2_\Phi \to (-3)_X^- (-4)_\Phi ]  = {}& 
 {M^3 \langle 1| \sigma^0 |3]^{2J}  \over 2 \mpl^4 (2 \omega)^{2J}} 
 \bigg [ c_\Box  I_0  -    { c_\triangleleft \over 2}   \tilde I_0  \bigg ] 
  ,  \nnl 
  \cM^{(1)}[1_X^- 2_\Phi \to (-3)_X^+ (-4)_\Phi ]  = {}& 
  {M^3 \langle 13 \rangle^{2J}   \over 2 \mpl^4} 
 \bigg [ \tilde  c_\Box  I_0 -    { \tilde c_\triangleleft \over 2}   \tilde I_0  \bigg ] 
,  \end{align} 
where the master integrals are defined as 
\begin{align}   
\label{eq:PT_Master-I0} 
 I_0 \equiv{} &  
   \mu^{2\epsilon}\int {d^d l  \over (2 \pi)^d}  { 1  
    \over  \big [ \boldsymbol{l}^2 -    \boldsymbol{p}^2 \big ] 
     (\boldsymbol{l}-\boldsymbol{p})^2   (\boldsymbol{l} - \boldsymbol{p}')^2   }
   = - {i \over 8 \pi \omega \boldsymbol{q}^2} \bigg [ {1 \over \varepsilon} 
   - \log \bigg ( { \boldsymbol{q}^2 \over \mu^2} \bigg ) \bigg ]  + \cO(\varepsilon)
   , \nnl 
  \tilde  I_0 \equiv{} &  
    \mu^{2\epsilon} \int {d^d l  \over (2 \pi)^d} 
{ 1 \over   
    (\boldsymbol{l}-\boldsymbol{p})^2   (\boldsymbol{l} - \boldsymbol{p}')^2 }  
   = {1 \over 8  |\boldsymbol{q}| } + \cO(\varepsilon) 
,  \end{align}
with  $d = 3- 2 \epsilon$, 
$1/\varepsilon = 1/\epsilon - \gamma  + \log  4 \pi$, 
$\mu$ is an arbitrary scale, 
and the implicit $ - i 0$ prescription for all propagators in the denominator. 
The first master integral is related to the box scalar integrals by 
$I_0  = 2 M \big [ I_\Box^{st} + I_\Box^{tu} \big ] + \cO(M^{-1})$, 
and it is purely imaginary. 
The second master integral is related to the massive triangle scalar integral by
$\tilde I_0  = - 4M  I_\triangleleft^t + \cO(M^{-1}) $, and is purely real. 
Both are non-analytic functions of $\boldsymbol{q}^2$, therefore they potentially contribute to the long-range potential. 

Given the structure of \cref{eq:POT_ci-Born,eq:POT_M1-Born-spinor}, one observation is that the leading helicity-conserving amplitudes are $J$-independent in the eikonal limit (after replacing the spinor bilinears using \cref{eq:FORM_SpinorContraction-Born}). 
Also, the non-minimal contributions proportional to $\re C_g$ are $J$-independent~\cite{Brandhuber:2019qpg} up to $\cO(\boldsymbol{q}^2)$ corrections (except for $J=3/2$, in which case $C_g$ is forced to vanish). 
However, spin dependence is present more generally in the Born regime. 
Furthermore, the helicity-conserving amplitudes display spurious poles at $\boldsymbol{q}^2 =  4 \omega^2$. 
These poles vanish in the eikonal limit, but they are present more generally in the Born regime. 
They are non-physical and have to cancel in observables.\footnote{%
Note that these spurious poles are also affected by rational terms of the form $\sim {1 \over\boldsymbol{q}^2 -  4 \omega^2}$, which are analytic at $\boldsymbol{q}^2 \to 0$~\cite{Bjerrum-Bohr:2025bqg}. }
On the other hand, the helicity-breaking amplitudes do not have any spurious poles.

The one-loop potential is calculated from the one-loop amplitude according to 
   \begin{align}   
V^{(1)}{}^{h}_{h'}(  \boldsymbol{p},  \boldsymbol{p}') ={} & 
\cM^{(1)}{}^{h}_{h'}   - {\cal I}^{(1)}{}^{h}_{h'}  
, \end{align} 
where the iteration term takes the form  
\begin{align}
\label{eq:POT_IterationTerm}
{\cal I}^{(1)}_{hh'}  = {}  & 
{(-)^{2J} \over 2M } \sum_{a} \int {d^d  \boldsymbol{l} \over (2 \pi)^d}    
{\cM^{(0)}[1_X^h 2_\Phi \to  l_X^{a} l'_\Phi ] 
\cM^{(0)}[l_X^a l'_\Phi \to (-3)_X^{h'}  (-4)_\Phi ]
\over \boldsymbol{l}^2    -  \boldsymbol{p}^2  }
,   \end{align}  
with the implicit $-i 0$ prescription in the denominator from now on. 
As discussed in Ref.~\cite{Cristofoli:2020uzm}, the iteration term needs a prescription for off-shell continuation, which should be regarded as part of the definition of the potential. 
This is due to the $\boldsymbol{l}$-integral being 3-dimensional, whereas momentum conservation together with on-shell conditions for intermediate states imposes
$|\boldsymbol{l}| = \omega$ in our kinematics.  
Here we regard the tree-level amplitudes as the on-shell ones in \cref{eq:POT_M0-spinor}, and simplify the numerator on the support of 
$\delta(\boldsymbol{l}^2 - \boldsymbol{p}^2)$, assuming momentum conservation $p_1 + p_2 = l + l'$ and the on-shell conditions $l^2 =0$, $l'{}^2 = M^2$.\footnote{%
In other words, we work with 
$\im {\cal I}^{(1)}_{hh'}$, and promote it to the complex function via
$i \pi \delta(\boldsymbol{l}^2    -  \boldsymbol{p}^2) 
\to {1 \over \boldsymbol{l}^2    -  \boldsymbol{p}^2 - i0 }$ at the last stage. }
After simplification we replace $s-M^2 \to 2 M \omega$, 
but we leave $l^0 = |\boldsymbol{l}|$ unconstrained in the integral. 
While the real part of the potential is prescription-dependent, we will show that our prescription yields a potential free of spurious poles for $J \leq 1$, whose leading helicity-conserving component in the eikonal limit is universal for all spins $0 \leq J \leq 2$.
 
Proceeding along these lines, we obtain the iteration terms in the form 
\begin{align} 
\label{eq:POT_Iteration} 
{\cal I}^{(1)}_{--}  = {}  &   
 {M^3 \langle 1|  \sigma^0  | 3 ]^{2J} \over 2  \mpl^4} \bigg \{  
   \sum_{k=0}^{2J} (-)^{k}  (2 \omega)^{4-2J - k}  \binom{2J}{k}   \Lambda_k  
+ 
\delta_{J2}    \bigg [   {1 \over (2 \omega)^4 } +  2 \re C_X   \bigg   ] \Lambda_4      
\bigg \} 
, \nnl  
{\cal I}^{(1)}_{-+}  =   {}  & 
          {M^3  \langle 13\rangle^{2J}   \over  (2 \omega)^{2J}\mpl^4 }       
\bigg [ \delta_{J2}  +   16\omega^4C_X   \bigg ]  \tilde \Lambda_{2J} 
,    \end{align}
where we have introduced the following family of auxiliary integrals:
\begin{align} 
\label{eq:POT_Lambda_n-def} 
\langle 1|  \sigma^0  | 3 ]^n \Lambda_n \equiv & 
\int {d^d  \boldsymbol{l} \over (2 \pi)^d}    
{   \langle 1|  l   | 3 ]^n 
\over   ( \boldsymbol{l}^2    -  \boldsymbol{p}^2 ) 
 (\boldsymbol{l}-\boldsymbol{p})^2   (\boldsymbol{l} - \boldsymbol{p}')^2   }
, \nnl 
\langle 1 3 \rangle^n \tilde \Lambda_n \equiv & 
\int {d^d  \boldsymbol{l} \over (2 \pi)^d}    
{   \langle 1|  \sigma^0 l   | 3 \rangle^n 
\over  ( \boldsymbol{l}^2    -  \boldsymbol{p}^2 )  (\boldsymbol{l}-\boldsymbol{p})^2   (\boldsymbol{l} - \boldsymbol{p}')^2   }
.  \end{align}
Clearly, $\Lambda_0 = \tilde \Lambda_0 = I_0$, while for $n>0$ these integrals can be calculated perturbatively in 
$\boldsymbol{q}^2/\omega^2$ and expressed as combinations of $I_0$ and $\tilde I_0$ in \cref{eq:PT_Master-I0} with rational coefficients. 
It is interesting to notice that, in standard GR,
$\mathcal{I}_{--}^{(1)}$ receives an additional contribution from intermediate opposite-helicity gravitons, which is non-negligible only in the Born limit. 
Without this contribution, the imaginary part and the spurious poles in the potential wouldn't cancel. 
This provides a nontrivial consistency check of the Born regime calculation. 
See \cref{app:ITER} for explicit expressions for  $n=1 \dots 4$. 

Subtracting the iteration terms in \cref{eq:POT_Iteration} from the amplitude in \cref{eq:POT_M1-Born-spinor} one obtains the one-loop potentials, 
   \begin{align}   
\label{eq:POT_V1}
{\bf J=0}: \quad  & 
V^{(1)} =  
{15 M^3 \omega^2 \over 32 \mpl^4 |\boldsymbol{q}| } 
\bigg ( 1 - {\boldsymbol{q}^2 \over 60 \omega^2} 
- \re C_g { \boldsymbol{q}^4 \over 15 }  \bigg )
  + \cO(|\boldsymbol{q}|^5)   
,\nnl   
{\bf J={1\over 2} }: \quad  & 
V^{(1)} =   
{15 M^3 \omega^2 \over 32 \mpl^4 |\boldsymbol{q}| } 
\bigg ( 1 -  {11 \boldsymbol{q}^2 \over 120 \omega^2} 
-   {7 \boldsymbol{q}^4 \over 960 \omega^4}
- \re C_g { \boldsymbol{q}^4 \over 15 }   
   \bigg )
  \begin{pmatrix} 
  1 & 0 \\ 0 & 1 
  \end{pmatrix}
     + \cO(|\boldsymbol{q}|^5)  
,\nnl  
{\bf J=1}: \quad  & 
V^{(1)}=   {15 M^3 \omega^2 \over 32 \mpl^4 |\boldsymbol{q}| } \begin{pmatrix} 
 1  -   {7 \boldsymbol{q}^2 \over 60 \omega^2} 
-  { \boldsymbol{q}^4 \over 96 \omega^4} 
- \re C_g { \boldsymbol{q}^4 \over 15 }  
 & 
 - {9 C_\gamma q_-^2  \over 15   } 
\Big ( 1 +  {7 \boldsymbol{q}^2 \over 18 \omega^2}    \Big ) 
\\ 
 - {9 C_\gamma^* q_+^2  \over 15 } 
\Big ( 1 +  {7 \boldsymbol{q}^2 \over 18 \omega^2}    \Big ) 
  & 
   1  -   {7 \boldsymbol{q}^2 \over 60 \omega^2} 
-  {\boldsymbol{q}^4 \over 96 \omega^4} 
- \re C_g { \boldsymbol{q}^4 \over 15 }   
  \end{pmatrix} 
  \nnl & 
    + \cO(|\boldsymbol{q}|^5) 
,\nnl   
{\bf J= {3\over 2}}: \quad  & 
V^{(1)} =   
{15 M^3 \omega^2 \over 32 \mpl^4 |\boldsymbol{q}| } 
\bigg ( 1 -  {11 \boldsymbol{q}^2 \over 120 \omega^2} 
-   { \boldsymbol{q}^4 \over 64 \omega^4}   \bigg )
  \begin{pmatrix} 
  1 & 0 \\ 0 & 1 
  \end{pmatrix}
    + \cO(|\boldsymbol{q}|^5)  
,\nnl    
{\bf J=2}: \quad  & 
V^{(1)}= {15 M^3 \omega^2 \over 32 \mpl^4 |\boldsymbol{q}| }  \begin{pmatrix} 
 1  -   {\boldsymbol{q}^2 \over 60 \omega^2} -  { \boldsymbol{q}^4 \over 30 \omega^4} 
- \re C_g { \boldsymbol{q}^4 \over 15 }    
 & 
 - {5 q_-^4  \over 3 } 
    \Big ( C_g + {7  \over 80 \omega^4} \Big )  
\\ 
 - {5 q_+^4  \over 3  } 
    \Big ( C_g^* + {7  \over 80 \omega^4} \Big )  
  & 
 1  -   {\boldsymbol{q}^2 \over 60 \omega^2} -  { \boldsymbol{q}^4 \over 30 \omega^4} 
- \re C_g { \boldsymbol{q}^4 \over 15 }    
  \end{pmatrix} 
  \nnl & 
    + \cO(|\boldsymbol{q}|^5) 
. \end{align} 
As advertised earlier, the imaginary parts cancel between the amplitude and the iteration terms.\footnote{%
Moreover, spurious poles at $\boldsymbol{q}^2 \to 4\omega^2$ cancel for $J \leq 1$, see the discussion in \cref{app:ITER_1LOOPPOT}.}
Furthermore, in the eikonal limit, the helicity-conserving one-loop potential is the same for all spins. 
As at tree level, the one-loop potential contains helicity-breaking components for $J=1$ and $J=2$, in the latter case even in the limit of minimal coupling. 
Helicity-breaking contributions are suppressed relative to the leading helicity-conserving amplitudes in the eikonal limit, but become relevant in the Born regime. 

 Our results in this section extend and complement earlier amplitude-based studies of gravitational scattering of massless particles by heavy sources. 
 Refs.~\cite{Bjerrum-Bohr:2014zsa,Bjerrum-Bohr:2016hpa} calculated the long-range one-loop amplitudes in GR, including classical and quantum contributions to the gravitational bending of massless scalars, fermions, and photons. 
Ref.~\cite{Brandhuber:2019qpg} investigated $R^3$ corrections to particle bending, while Ref.~\cite{AccettulliHuber:2020oou} studied helicity mixing, deflection angles, and time delays for photons and gravitons with non-minimal gravitational couplings in the eikonal limit.
Furthermore, Ref.~\cite{Bautista:2021wfy} studied the relation between amplitudes and massless wave scattering in black-hole backgrounds, while Ref.~\cite{Correia:2024jgr} developed the Born-regime description of gravitational scattering beyond the eikonal approximation.
Our calculation extends these studies by systematically deriving classical one-loop potentials for any spin $J \leq 2$ of the massless particle, including at the same time higher-dimensional gravitational interactions and beyond-eikonal corrections. 
These results provide the starting point for the wave-optics lensing analysis in the next section.

\section{Application to lensing} 
\label{sec:LENS}

In this section we use the potentials calculated in \cref{sec:POT} through 2PM order in the Born regime to derive gravitational lensing observables.  
Several recent works have explored gravitational lensing from complementary perspectives. Ref.~\cite{CarrilloGonzalez:2025gqm} established a connection between the diffraction integral and gravitational scattering amplitudes, including corrections beyond the leading eikonal approximation. 
Frequency- and polarization-dependent lensing, including helicity mixing, have been explored within GR~\cite{Oancea:2022szu,Pijnenburg:2024btj}. 
In modified gravity, polarization-dependent~\cite{Ezquiaga:2020dao} and beyond-geometric-optics \cite{Menadeo:2024uoq} effects were studied. 
More recently, Ref.~\cite{Garoffolo:2026hyx} investigated wave-optics lensing with curvature-modified propagation beyond GR, focusing on the low-frequency behavior of the amplification factor.
Finally, Ref.~\cite{Bruyere:2026xzb} revisited the diffraction integral beyond the leading eikonal approximation, while Ref.~\cite{Carrillo-Gonzalez:2026oov} developed a 3D Green's-function approach to wave-optics lensing, including finite-distance and post-Born corrections.

The main focus of this section is on the lensing signatures of higher-dimensional $RFF$ and $R^3$ operators in \cref{eq:INT_L-beyondGR}. 
Using the long-range potentials derived from on-shell amplitudes, we calculate polarization-dependent amplification and time delays for electromagnetic and gravitational waves in both the wave-optics and geometric-optics regimes.

\subsection{Lensing formalism} 
   
\begin{figure}
    \centering
    \includegraphics[width=0.9\linewidth]{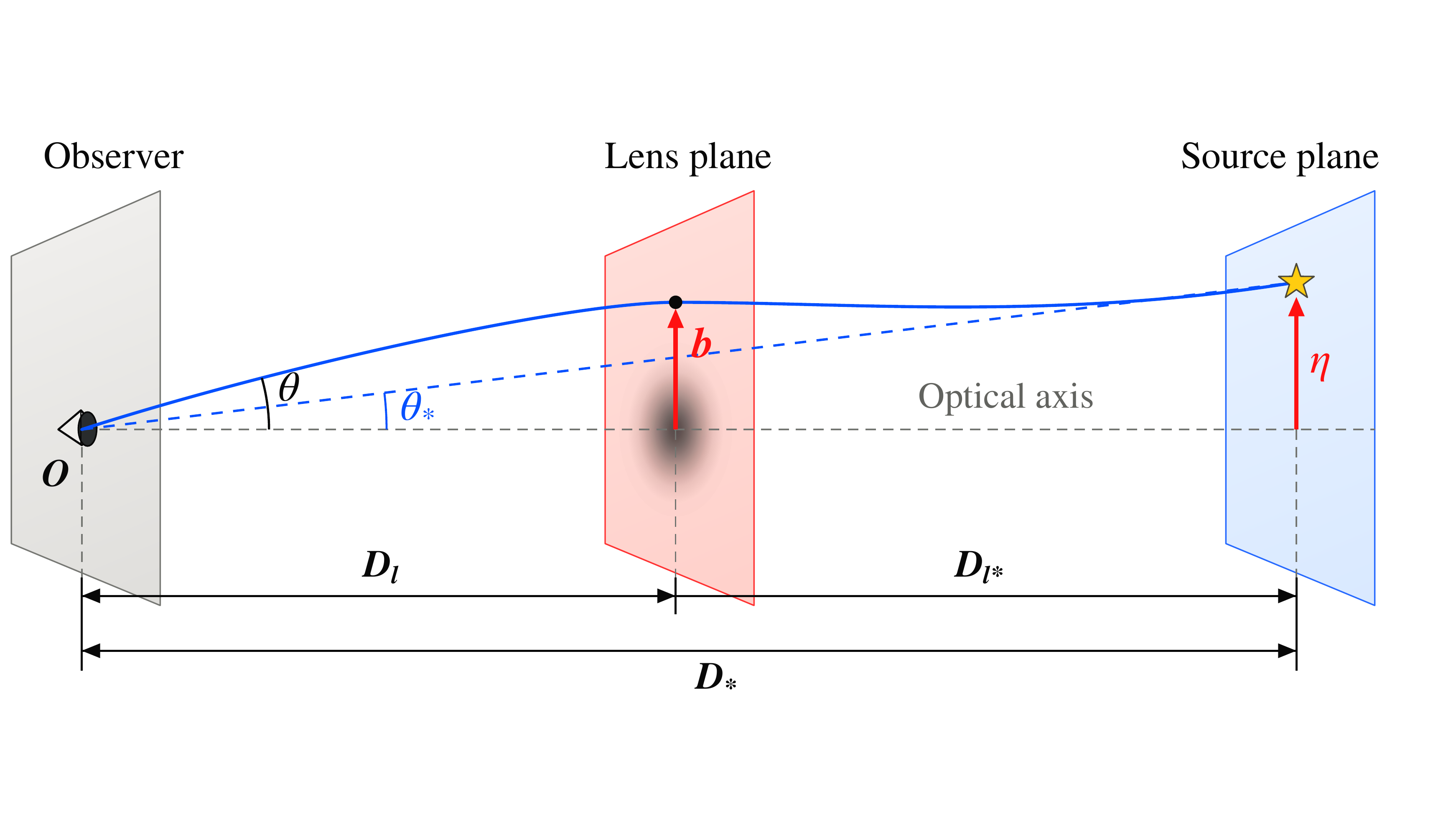}
    \caption{Schematic view of the observer-lens-source system.}
    \label{fig:LENS_framework}
\end{figure}

Let us briefly summarize the standard lensing formalism~\cite{Nakamura:1999uwi}.  
Our coordinates are illustrated in \cref{fig:LENS_framework}. 
We place the observer at $\boldsymbol x=0$, a lens at 
$\boldsymbol x_l =(\boldsymbol 0,D_l)$,  and the source at 
$\boldsymbol x_*=(\boldsymbol\eta,D_*)$. 
A ray crosses the lens plane at $(\boldsymbol b,D_l)$,  with $b=|\boldsymbol b|$. 
We denote the lens-source distance by $D_{l*}=D_*-D_l$ and define
$D \equiv \frac{D_*D_l}{D_{l*}}$. 
We work in the small-angle approximation, 
$|\boldsymbol\eta|\ll D_*$ and $b \ll D_l,D_{l*}$,
and we define  
$\boldsymbol \theta \equiv \boldsymbol b/D_l$, 
$\boldsymbol \theta_*  \equiv \boldsymbol \eta/D_*$, 
with $\theta = |\boldsymbol \theta|$.  
We neglect cosmological redshift factors. 

The amplification $F$ evaluated at the observer position is defined as 
$\phi(\boldsymbol 0) = F  \phi_0(\boldsymbol 0)$, 
where 
$\phi_0 (\boldsymbol x)$ 
is the spherical wave emitted by the source, and 
$\phi(\boldsymbol x)$ is the lensed wave. 
For $J > 0$, both $\phi$ and $\phi_0$ are 2-component vectors describing the two helicities of the scattered wave, and consequently $F$ becomes a $2 \times 2$ matrix: 
 \begin{align}  
F = \begin{pmatrix} 
 F^{--} & F^{-+} 
 \\ 
 F^{+-} & F^{++}  
\end{pmatrix} 
.   \end{align}  
Within the leading paraxial and thin-lens approximations, its diffraction-integral representation is 
 \begin{align}  
 \label{eq:LENS_DiffractionIntegral}
F = 
{ \omega D \over 2 \pi i }  \int  d^2 \boldsymbol{\theta}
\exp \bigg ( i  \omega  \bigg [ 
 { D (  \boldsymbol{  \theta} - \boldsymbol{\theta}_*)^2  \over 2} \mathbbm{1}
- \psi_J ( D_l \boldsymbol{\theta} )   \bigg ]   \bigg ) 
,   \end{align} 
where $\omega = 2 \pi f$ and $f$ is the frequency of the lensed wave. 
The first term in the square bracket represents the geometric contribution to the propagation time, while the second describes the gravitational time delay induced by the lens (we use the subscript $J$ to stress its dependence on the spin of the scattered wave). 
It can be related to the potential calculated from on-shell amplitudes by 
\begin{align} 
\label{eq:LENS_Lensing-potential}
\psi_J(\boldsymbol{b})  =    { 1  \over 2 \omega^2 } \int dz\, U(\boldsymbol{b},z)
\simeq     -    { 1  \over 4 M \omega^2 } \int {d^{d-1} \boldsymbol{q}_\bot \over (2\pi)^{d-1} }
e^{i \boldsymbol{q}_\bot \boldsymbol{b} }  V(  \boldsymbol{p},  \boldsymbol{p}')|_{q_z  = 0}
,      \end{align}   
where $\boldsymbol{q}= (\boldsymbol{q}_\bot, q_z)$ in the frame where  
$\boldsymbol{p}=(\boldsymbol 0,\omega)$. 
In the second step above  the $z$-integral range $[-D_l,D_{l*}]$ is approximated by $[-\infty, \infty]$. 
The normalization of \cref{eq:LENS_DiffractionIntegral} is such that 
$F = \mathbbm{1}$ for $ \psi = 0$. 

For the rotationally invariant lens considered here, the helicity structure of the potentials derived earlier implies
\begin{align}
\label{eq:LENS_PsiMatrix}
\psi_J(\boldsymbol{b})
&=
d_J(b)\,\mathbb{1}
+ H_J(\boldsymbol{b})
, \qquad 
H_J(\boldsymbol{b})
=
\begin{pmatrix}
0 & h_J(b)\,b_-^{2J}
\\
h_J(b)^*\,b_+^{2J} & 0
\end{pmatrix}
, \end{align}
$b_\pm= b_x\pm i b_y$.
The radial functions $d_J$ and $h_J$ will be calculated in the following via the Fourier transforms of the helicity-conserving and helicity-violating potential entries in \cref{eq:POT_V0,eq:POT_V1}. 
While $d_J$ is real,  $h_J$ is in general complex, since the non-minimal
couplings $C_\gamma$ and $C_g$ need not be real.
Defining 
$\Delta_J(b) \equiv |h_J(b)| b^{2J}$, 
and introducing the eigenvalues of the lensing-potential matrix: 
$\xi_J^\pm(\theta) = 
d_J(D_l \theta) \pm \Delta_J(D_l \theta)$, 
\cref{eq:LENS_DiffractionIntegral} can be rewritten as 
 \begin{align}
\label{eq:LENS_DiffractionMatrix}
F = 
\frac{\omega D}{2\pi i}
\sum_{\alpha =\pm} \int d^2\boldsymbol{\theta}\,
\exp \Big ( i \omega T_{\alpha}(\boldsymbol{\theta},\boldsymbol{\theta}_* ) \Big )  
P_\alpha(\boldsymbol{\theta}) 
,  \end{align}
where $T_\alpha$ are the two Fermat potentials and $P_\alpha$ are the corresponding projectors:
\begin{align}
T_{\alpha}(\boldsymbol{\theta},\boldsymbol{\theta}_* )  
\equiv 
{D \over 2 } (\boldsymbol{\theta}-\boldsymbol{\theta}_*)^2
- \xi_J^\alpha (\theta) 
, \qquad 
P_\alpha(\boldsymbol{\theta})  \equiv 
{1 \over 2}    \bigg [  \mathbb{1} +  \alpha {H_J(D_l \boldsymbol{\theta}) \over \Delta_J(D_l \theta)} \bigg ]  
.\end{align}   
Note that the projectors have a smooth limit  as 
$\Delta_J \to 0$.  

We choose the coordinate frame where the source displacement is along the $x$ axis: 
$\boldsymbol\theta_*=(\theta_*,0)$, 
and parametrize  $b_\pm= b e^{\pm i\varphi}$. 
Integrating over $\varphi$ we obtain 
\begin{align}  
\label{eq:LENS_F-integrated} 
F^{\pm \pm}  &=   
\frac{\omega D}{2 i} e^{  i{\omega D \theta_*^2 \over 2} }
\sum_{\alpha =\pm} \int_0^\infty d \theta \theta J_0 \Big (  \omega  D \theta_* \theta \Big ) 
\exp \bigg [ i \omega \bigg ( {D \theta^2 \over 2} - \xi_J^\alpha(\theta) \bigg ) \bigg ] 
, \nnl 
F^{\mp \pm} &=   
(-)^J \frac{\omega D}{2 i} 
e^{ i {\omega D \theta_*^2 \over 2} }
\sum_{\alpha =\pm} \alpha 
 \int_0^\infty d \theta \theta J_{2J} \Big ( \omega  D \theta_* \theta \Big ) 
e^{ \pm i  \delta}
\exp \bigg [ i \omega \bigg ( {D \theta^2 \over 2} - \xi_J^\alpha(\theta) \bigg ) \bigg ]   
 , \end{align}  
 where $\delta \equiv \arg [ h_J(D_l \theta) ]$. 
Assuming that $\delta$ is $\theta$-independent,\footnote{%
This is always true for $J=1$, in which case 
$\delta = {\rm arg} C_\gamma$. 
For $J=2$ this holds in general only for $\im C_g = 0$, in which case $\delta =0,\pi$. 
For $\im C_g \neq 0$, $\delta$ is $\theta$-independent at leading PM order, but generally becomes 
$\theta$-dependent at 2PM.} the structure of the amplification matrix in the helicity basis is given by
\begin{align}  
\label{eq:LENS_F-structure}
F = \begin{pmatrix}  F_d  &  e^{i \delta} F_h \\  e^{- i \delta} F_h  & F_d \end{pmatrix} 
,  \end{align} 
where $F_d = F^{\pm \pm}$ and  $F_h = F^{\mp \pm}|_{\delta = 0}$. 
The matrix in \cref{eq:LENS_F-structure} is diagonalized by rotating the helicity basis by 
$U ={1\over \sqrt 2}  
  \begin{pmatrix} e^{- i \delta/2} &  e^{i \delta/2}   
 \\ - i e^{-i \delta/2}  &  i e^{i \delta/2}     \end{pmatrix} $. 
 In this basis  the amplification factor takes the diagonal form
\begin{align}  
\label{eq:LENS_F-diagonal}
U F U^\dagger =  \begin{pmatrix}  F_d +  F_h   & 0 \\ 0 & F_d -  F_h \end{pmatrix} 
. \end{align} 
In particular, for $\delta = 0$, the diagonal basis is just the linear polarization basis ($[\hat x,\hat y]$ for $J=1$, or $[+,\times]$ for $J=2$).

Consider now the limit $\omega R_s \gg 1$ of  \cref{eq:LENS_DiffractionMatrix}. 
This is the geometric optics limit\footnote{%
Given \cref{eq:FORM_BornRegime}, the geometric optics limit necessarily implies the eikonal limit 
$|\boldsymbol{q}|  \ll \omega$, such that the hierarchy 
$ |\boldsymbol{q}| R_s \ll 1 \ll \omega R_s$ is feasible.}  where the diffraction integral can be approximated using the stationary phase method. 
In this limit, the integral in \cref{eq:LENS_DiffractionMatrix} is dominated by $\boldsymbol{\theta}$ satisfying 
$\nabla_{\boldsymbol{\theta}} T_{\alpha} = 0$, 
which leads to the lens equation 
\begin{align} 
\label{eq:LENS_lens-equation} 
D \big ( \boldsymbol{\theta}-\boldsymbol{\theta}_* \big ) 
=   \nabla_{\boldsymbol{\theta}}
\xi_J^\alpha (\boldsymbol{\theta}) 
.   \end{align} 
Denoting the solutions of \cref{eq:LENS_lens-equation} by 
$\boldsymbol{\theta}_{\alpha j}$, we expand  
$T_\alpha = T_{\alpha j}  +  {1 \over 2}  (  \boldsymbol{  \theta} - \boldsymbol{\theta}_{\alpha j})_n {\cal H}^{nm}_{\alpha j}(  \boldsymbol{\theta} - \boldsymbol{\theta}_{\alpha j})_m + \dots  $,
where $T_{\alpha j}  \equiv 
T_{\alpha}(\boldsymbol{\theta}_{\alpha j},\boldsymbol{\theta}_* )$,  
and the Hessian is 
${\cal H}^{nm}_{\alpha j} \equiv   {\partial^2  \over  \partial \theta_n \partial \theta_m} T_\alpha |_{\boldsymbol{\theta}=\boldsymbol{\theta}_{\alpha j}} 
 =  D \delta_{mn} -  {\partial^2  \over  \partial \theta_n \partial \theta_m} 
 \xi_J^\alpha |_{\boldsymbol{\theta}=\boldsymbol{\theta}_{\alpha j} } $. 
Then the amplification matrix in \cref{eq:LENS_F-structure} can be approximated as\footnote{This approximation assumes isolated, nondegenerate stationary points. Near caustics, where 
$\det {\cal H}_{\alpha j} = 0$, the Gaussian approximation fails and one must return to the diffraction integral.}
\begin{align}  
\label{eq:LENS_F-geometric}  
 F_d \simeq  {D \over 2} \sum_{\alpha = \pm} \sum_j {e^{i \omega T_{\alpha j}  - i\pi n_{\alpha,j}/2} 
 \over \sqrt{|\det {\cal H}_{\alpha j}| }} 
 , \nnl 
 F_h \simeq {D  \over 2} \sum_{\alpha = \pm} \alpha  \sum_j {e^{i \omega T_{\alpha j}  - i\pi n_{\alpha,j}/2} 
 \over \sqrt{|\det {\cal H}_{\alpha j}| }} 
 ,   \end{align} 
where $n_{\alpha j}=0,1,2$ is the number of negative eigenvalues of ${\cal H}_{\alpha j}$ (which distinguishes whether
$\boldsymbol{\theta}_{\alpha j}$ 
is a minimum, a saddle point, or a maximum). 
For $\boldsymbol\theta_*=(\theta_*,0)$ with  $\theta_* \neq 0$, all stationary points lie on the $x$-axis. 

Retaining the leading polarization-dependent phase shifts while neglecting the polarization-dependent corrections to the magnifications: $\det {\cal H}_{+j} \simeq \det {\cal H}_{-j} \equiv \det {\cal H}_j$, and also $n_{\pm j}= n_j$, 
the eigenvalues of the amplification matrix can be written as 
\begin{align}  
\label{eq:LENS_FdpmFh-geometric}
F_d\pm F_h \simeq
\sum_j \sqrt{\mu_j}\ e^{i\omega T_{\pm j}-i\pi n_{ j}/2}  
,    \end{align}  
where $\mu_j \equiv D^2/|\det {\cal H}_j|$ is the magnification of the $j$-th image.
At this order, the two diagonal entries differ solely through the polarization-dependent time-delay functions $T_{\pm j}$, 
where 
$T_{\alpha j} \simeq T_j  - \alpha\Delta_J(D_l |\theta_j|)$. 
Consequently,  in the time domain, the polarization-dependent phase shifts translate into different arrival times for the corresponding wave packets~\cite{Ezquiaga:2020dao}. 
Thus, an initially coincident pair of polarization components may arrive with a relative delay $\Delta t_j$.
This effect can manifest itself as a modification of the observed polarization content of the waveform.
In the geometric optics limit and in the polarization eigenbasis, the difference in arrival times between the two eigenmodes of a given image is
\begin{align}  
\Delta t_j \equiv{} & 
 \frac{d}{d\omega} \Big[\omega \big(T_{+j}  - T_{-j}   \big) \Big] 
 \simeq
-2\frac{d}{d\omega} \Big[
\omega\Delta_J(D_l |\theta_j|)\Big ] 
,  \end{align}
where $\boldsymbol\theta_j = (\theta_j,0)$ is the image position in the absence of helicity violation ($\Delta_J \to  0$), and we neglected quadratic and higher terms in $\Delta_J$. 
Note that $\theta_j$ in general also depends on $\omega$. 

The interference of distinct images in \cref{eq:LENS_FdpmFh-geometric} induces an oscillatory frequency dependence in the phase difference between $F_d+F_h$ and $F_d-F_h$.
We characterize these oscillations by $\Delta_F$ defined as:\footnote{%
Strictly speaking, the relative group delay is given by ${d \over d \omega} \big[\arg(F_d+F_h)-\arg(F_d-F_h)\big]$.
Nevertheless, $\Delta_F$ defined in \cref{eq:Delta_F_pm_phase} is sufficient to characterize the interference effects of interest.}
\begin{equation}\label{eq:Delta_F_pm_phase}
    \Delta_F=\frac{1}{\omega} \Big[\arg(F_d+F_h)-\arg(F_d-F_h)\Big]
. \end{equation}
As is well known, in the helicity-conserving limit and with the Newtonian lensing potential, the lens equation in \cref{eq:LENS_lens-equation} has two solutions for $\theta_*\neq 0$. 
Let us define $r \equiv \sqrt{\mu_2/\mu_1}$ and assume $0 < r <1 $ (image 1 is stronger). 
In such a case, we can approximate\footnote{%
Here, we assume that $\Delta_J$ is approximately independent of $\omega$. 
Otherwise one should replace 
$\Delta t_1 \to  -2 \Delta_J(D_l |\theta_1|)$ in \cref{eq:LENS_DeltaF-geo} and in the paragraph below.
We also assume $\omega \big | \Delta_J(D_l |\theta_1|)-\Delta_J(D_l |\theta_2|) \big | \ll 1$.  }
 \begin{align} 
 \label{eq:LENS_DeltaF-geo}
\Delta_F\simeq
\Delta t_1    +  A_{\Delta}   \frac{
(1- r^2) (\cos\beta+r) } {1+2r\cos\beta+r^2}
,  \end{align}      
where 
$\beta  \equiv \omega(T_2-T_1)  - \frac\pi2(n_2-n_1)$,
and
$A_{\Delta} \equiv {2 r \over 1 - r^2} 
\big [\Delta_J(D_l |\theta_1|)-\Delta_J(D_l |\theta_2|) \big ]$.
This describes non-sinusoidal oscillations with the average $\langle \Delta_F \rangle = \Delta t_1$, the (signed) amplitude 
$A_{\Delta} = (\Delta_F|_{\cos \beta = 1} - \Delta_F|_{\cos \beta = -1})/2$, and the midpoint 
$\Delta_F^0 = 
(\Delta_F|_{\cos \beta = 1} + \Delta_F|_{\cos \beta = -1})/2 = \Delta t_1 - r A_{\Delta}$. 

Outside the geometric-optics regime, the amplification factor must be determined from the full diffraction integral.
For generic lens configurations, this can be done numerically using specialized software such as \verb|GLoW|~\cite{Villarrubia-Rojo:2024xcj}.
However,  these implementations do not directly account for matrix-valued helicity-mixing effects. 
For this reason, below we will develop analytic approximations to the amplification matrix in the wave-optics regime for $J=1$ and $J=2$.

\subsection{Electromagnetic wave lensing}  

For $J=1$, the helicity-conserving potential contains the GR contribution and, at 2PM order, the universal correction proportional to $\re C_g$. 
The helicity-violating potential is instead proportional to
$C_\gamma$, which parametrizes the non-minimal photon-graviton interaction. 
In the limit $C_\gamma \to 0$ helicity violation vanishes at the order considered here.  
Given the $J=1$ tree-level and one-loop potentials in \cref{eq:POT_V0,eq:POT_V1}, we calculate the Fourier transforms in \cref{eq:LENS_Lensing-potential} to obtain 
 \begin{align}  
\label{eq:LENS_d/Delta-photon}
d_1(b) &=  
 {M   \over   2 \pi \mpl^2  }    \bigg [  \log \bigg (  { b \over b_0}  \bigg )
 -    { 15 M   \over 128   \mpl^2 b   }   
 \bigg ( 
 1 +  { 7 \over  60 \omega^2 b^2 } 
-  {3 \over 32   \omega^4  b^4 }  
 -  { 3 \re C_g    \over 5 b^4}  
 \bigg )  \bigg ] 
 , \nnl 
 \Delta_1(b) &=    { | C_\gamma |   M   \over    \pi \mpl^2 b^2  }   \bigg [
 1  -    { 27  M   \over 256    \mpl^2 b   }
  \bigg (  1   -  {35 \over 18 \omega^2 b^2 }    \bigg )     \bigg ]
,      \end{align}  
where $b_0 \gg b$  is a reference distance scale introduced to regularize the infrared divergence of the  Fourier transform. 
This determines the eigenvalues of the lensing potential,  
$\xi_1^\pm = d_1(D_l \theta) \pm \Delta_1(D_l \theta)$, which can be inserted in~\cref{eq:LENS_F-integrated}.  
Note that the effective theory is not reliable for 
$b$ smaller than $l_\gamma \equiv \sqrt{|C_\gamma |} $~\cite{Bellazzini:2021shn}. 
Within the validity regime, the helicity-dependent corrections to the gravitational time delay remain parametrically smaller than the GR contribution.

\begin{figure}[tb]
    \centering
    \includegraphics[width=0.48 \linewidth]{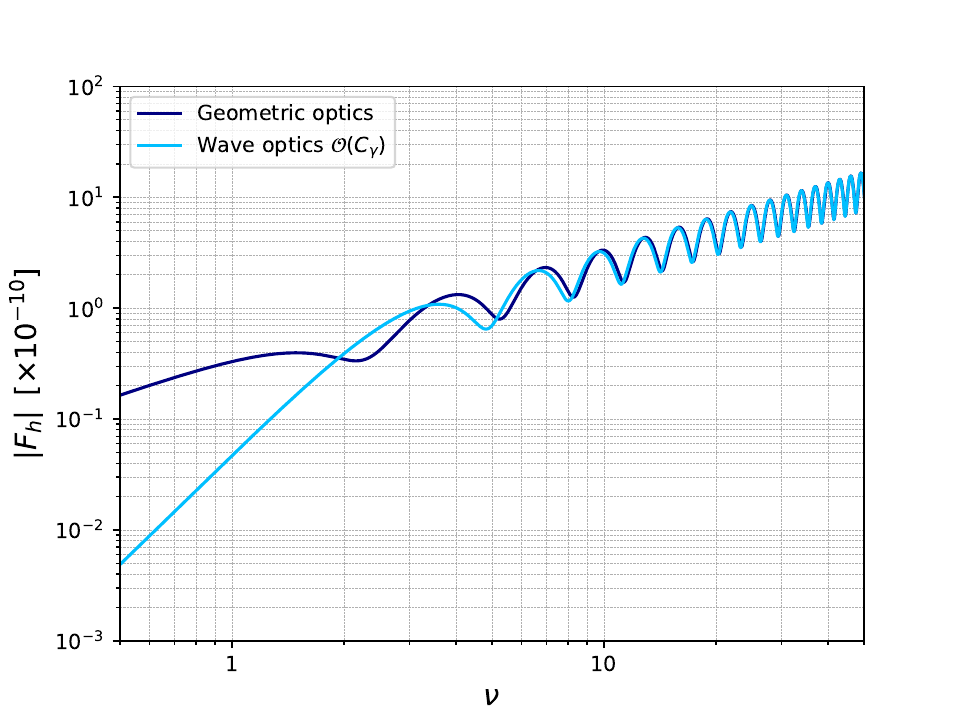}
 \includegraphics[width=0.48\linewidth]{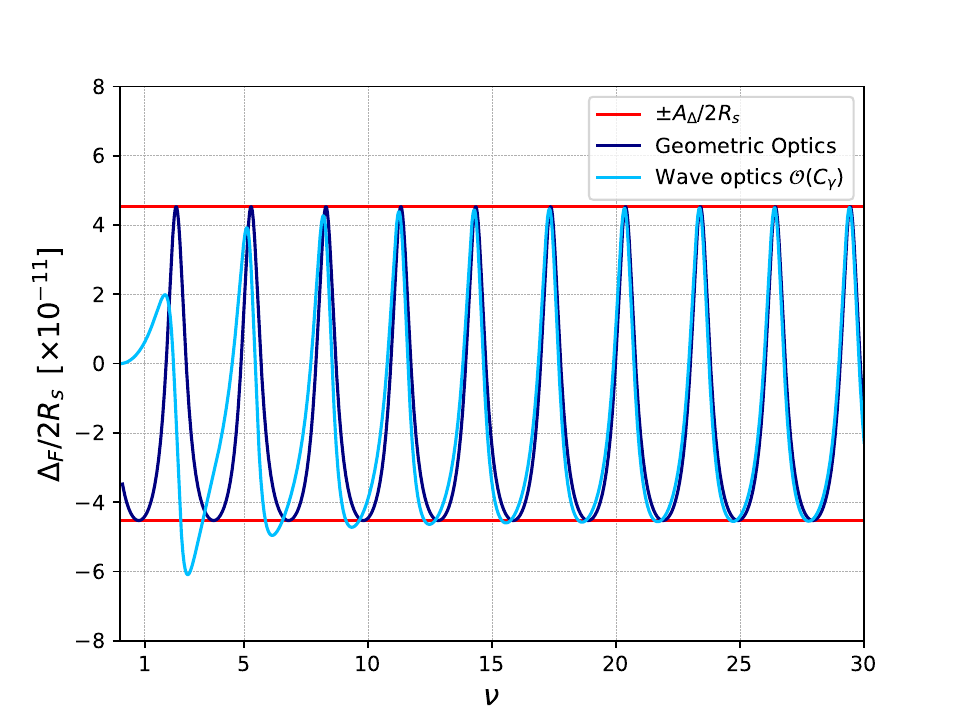}
 \caption{ 
{\bf Left:} Magnitude of $F_h$ for $J=1$ as a function of the dimensionless frequency 
$\nu= 2 \omega R_s$. 
We choose the parameters 
$M=10^6M_\odot$, 
$D_{l*}=10^{2}$~AU, 
$l_\gamma=10^3$km, 
$\theta_*=\theta_E = \sqrt{2 R_s \over D}$, and assume 
$D_{l*}\ll D_l\simeq D_*$.  
The dark blue curve represents the geometric-optics approximation in \cref{eq:LENS_F-geometric,eq:THETA_GO}, while the light blue one is the analytic wave-optics 
$\mathcal{O}(C_\gamma)$ expression in \cref{eq:F_Matrix_photon}.
The geometric- and  wave-optics results coincide for $\nu \gg 1$, while deviations become significant at smaller frequencies.
{\bf Right:} For the same parameters, the dimensionless phase difference $\Delta_F/2R_s$ defined in \cref{eq:Delta_F_pm_phase}. 
The amplification factors contain contributions from both $j=1,2$ images in \cref{eq:THETA_GO}, and the oscillations arise from interference between the images. 
The red horizontal lines indicate the amplitude of oscillations given in the geometric-optics limit in \cref{eq:Delta_F_pm_phase_photon}.
$\Delta_F$ deviates from the geometric optics approximation for $\nu \lesssim 5$, but remains significant for $\nu \gtrsim 1$ (corresponding to $f \gtrsim 8$~mHz for this configuration).
In the deep wave optics limit $\Delta_F$ goes to zero.  
\label{fig:GO_vs_linearCgamma_abs} }
\end{figure}

\begin{figure}[tb]
    \centering
\includegraphics[width=0.48\linewidth]{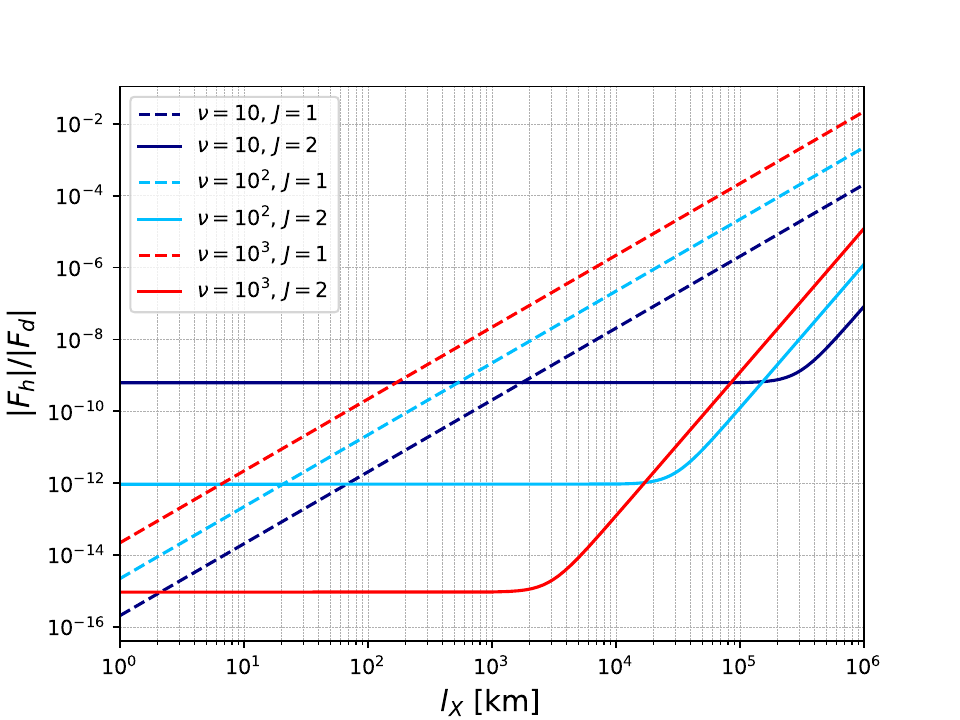}
\includegraphics[width=0.48\linewidth]{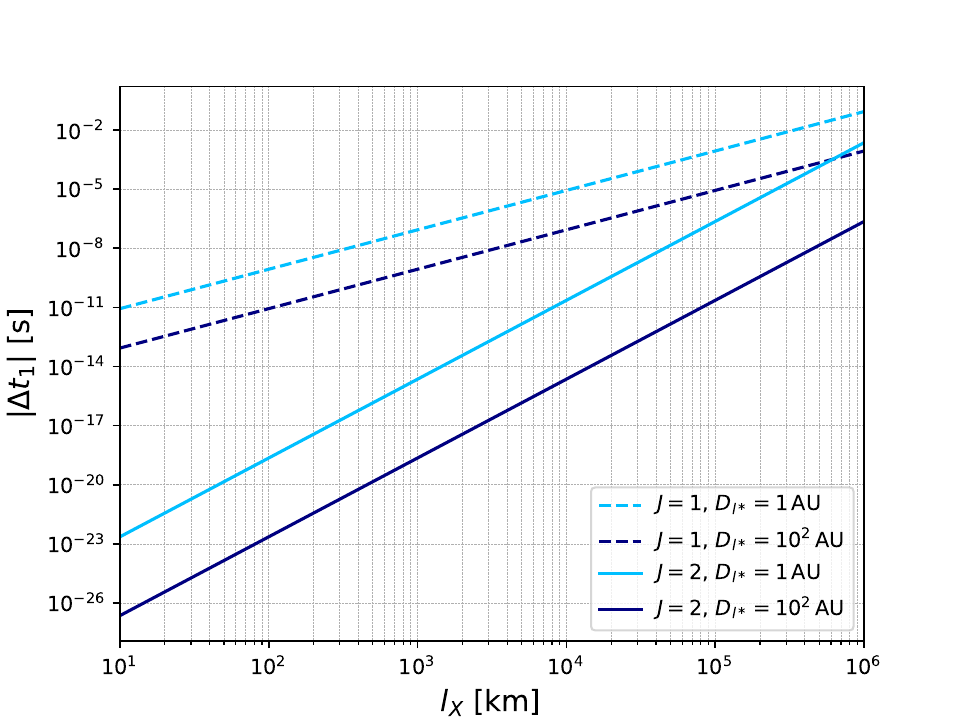} 
    \caption{
{\bf Left:} Ratios of the magnitudes of $F_h$ and $F_d$ for $J=1$ (dashed lines) and $J=2$ (solid lines) as a function of the length scale $l_X=|C_X|^{1 \over 2J}$ for the same parameters $D_{l*}$ and $\theta_*$ as in  \cref{fig:GO_vs_linearCgamma_abs}. 
The colors correspond to three different values of the dimensionless frequency $\nu$: $10$ (dark blue), $10^2$ (light blue), and $10^3$ (red).   
For $F_h$ and $F_d$ we use the analytic expressions in \cref{eq:F_Matrix_photon,eq:F_Matrix_graviton}, which capture the leading helicity-conserving and -violating contributions.
The change of slope for $J=2$ reflects the crossover between the GR and $C_g$ contributions to helicity violation. 
{\bf Right:}
The magnitude of the time delay $\Delta t_{1}$, defined in \cref{eq:Delta_F_pm_phase_photon} for $J=1$ (dashed lines) and in \cref{eq:Delta_F_pm_phase_graviton} for $J=2$ (solid lines), for two values of $D_{l*}$.   
The dark blue (light blue) lines correspond to $D_{l*} = 1 (100)\,$AU.   
For both plots we use $M= 10^{6} M_\odot$, and ensure that the parameters are everywhere inside the EFT validity regime: $l_X \ll D_l \theta_E$.  
      \label{fig:LENS_lX-dependence}    }
\end{figure}

Using \cref{eq:LENS_F-integrated,eq:LENS_d/Delta-photon} allows one to numerically calculate the amplification matrix, 
including the effects of $C_\gamma$, the 2PM corrections, and terms beyond the leading eikonal approximation.
The results are illustrated in \cref{fig:GO_vs_linearCgamma_abs,fig:LENS_lX-dependence}. 
It is worth noting that the $\theta$ integrals in  \cref{eq:LENS_F-integrated} are perfectly finite, even if 
$\xi_1^\alpha(\theta)$ is singular as $\theta \to 0$.
Physically, the finite EFT validity range introduces a cutoff $\theta_c > 0$ on the integral, below which the theory is not reliable. 
However, the contribution from this region is suppressed by the factor $\theta^1 (\theta^3)$ in the integrand of $F_d (F_h)$, therefore there is no practical need to implement the cutoff at the order we are working.

In the following we discuss some analytic approximations. 
Let us first sketch the leading effects of $C_\gamma$ in the geometric-optics limit, ignoring the 2PM corrections.  
For $\theta_* = 0$, in GR at leading order, the lens equation \cref{eq:LENS_lens-equation} is solved by 
$|\boldsymbol{\theta}| = \theta_E$, 
where $\theta_E \equiv \sqrt{M \over   2 \pi \mpl^2 D} = \sqrt{2 R_s \over D}$ is the angular radius of the Einstein ring. 
In the presence of  $C_\gamma$, the Einstein rings undergo a splitting associated with the two polarization eigenmodes: 
   \begin{align} 
\theta_{\pm} =     \theta_E \bigg ( 1 \mp  {2 |C_\gamma |  \over D_l^2 \theta_E^2} \bigg )  
.     \end{align}    
For $\theta_* \neq 0$, the solutions of the lens equation lie on the $x$ axis, $\boldsymbol{\theta}_j = (\theta_j,0)$, 
with 
$\theta_{1,2}    =  
{\theta_* \over 2 } \bigg ( 1 \pm   \sqrt {1   + {4 \theta_E^2  \over  \theta_*^2 }  } \bigg ) $ in the GR limit at leading order. 
In the presence of  $C_\gamma$, the two images are split as 
 \begin{align}\label{eq:THETA_GO}  
\theta_{\pm j}   =   \theta_j \mp 
{4   |C_\gamma |   \theta_E^2 \over 
D_l^2  \theta_j  \big [  2 \theta_E^2  + \theta_*  \theta_j   \big ]  } 
.    \end{align}  
The arrival time delay between the two polarization eigenstates of a given image is  
 \begin{align} 
\label{eq:LENS_Deltat-photon}
\Delta t_j \simeq   & 
- { 8 | C_\gamma |   R_s    \over  D_l^2 \theta_j^2   } 
.  \end{align} 
In particular, 
$\Delta t_j  \sim R_s$ for 
$| C_\gamma | \sim D_l^2 \theta_j^2$, 
which shows that, within the EFT validity regime $l_\gamma \ll D_l |\theta_j|$,  the time delay cannot parametrically exceed the Schwarzschild radius of the lens. 
The oscillations of the polarization-dependent phase delay are described by \cref{eq:LENS_DeltaF-geo} with 
\begin{align}
\label{eq:Delta_F_pm_phase_photon} 
  \Delta t_1  \simeq &  
-{ 4 |C_\gamma| D_*  r  \over D_l D_{l*} } 
,  \qquad 
A_{\Delta}   \simeq   
 { \Delta t_1  \over r}  
,  \end{align}
and  
$r = { \big [ x_* - \sqrt{4 + x_*^2} \big ]^2  \over 4}$, 
$x_*\equiv\frac{\theta_*}{\theta_E}$. 
As a consequence, the midpoint of the oscillations vanishes for $J=1$: 
   \begin{align}    
 \Delta_F^0    \simeq  0 
,   \end{align}   
as can be verified in the right panel of \cref{fig:GO_vs_linearCgamma_abs}.
Note also that $A_{\Delta}$ is independent of $x_*$. 

This shows that the lensing-induced polarization delay increases as the source approaches the lens. 
Solving this for $C_\gamma$ we obtain 
 \begin{align} 
l_\gamma\simeq 3 \times 10^3\,\mathrm{km}
\left(\frac{|\Delta t|}{1\,\mu\mathrm{s}}\right)^{1/2}
\left(\frac{D_{l*}}{1\,\mathrm{AU}}\right)^{1/2}
 .\end{align}   
 Assuming a prospective sensitivity to microsecond time delays~\cite{Nimmo:2020sva,Wucknitz:2020spz,CHIMEFRB:2022xzl} and  $D_{l*}$ of the order of the astronomical unit, $l_\gamma \sim 10^4$~km can be probed. 
This is within the EFT validity regime, 
$l_\gamma \ll D_l \theta_E$, already for $M \gtrsim M_\odot$. 
However, the geometric optics approximation requires $M \gtrsim 10^4 M_\odot$ for the LIGO and Einstein Telescope frequency band.

More generally, without assuming the geometric-optics  limit,  the amplification matrix is calculated from~\cref{eq:LENS_F-integrated}: 
 \begin{align} 
F_d &= 
\frac{\omega D}{2 i} e^{  i{\omega D \theta_*^2 \over 2} }
\sum_{\alpha =\pm} \int d \theta \theta J_0 \big ( \omega  D \theta_* \theta \big ) 
\exp \bigg [ i \omega \bigg ( {D \theta^2 \over 2} - \xi_1^\alpha(\theta) \bigg ) \bigg ]  
, \nnl 
F_h  &=   
- \frac{\omega D}{2 i} e^{  i{\omega D \theta_*^2 \over 2} }  
\sum_{\alpha =\pm} \alpha 
 \int d \theta \theta J_2 \big ( \omega  D \theta_* \theta \big ) 
\exp \bigg [ i \omega \bigg ( {D \theta^2 \over 2} - \xi_1^\alpha(\theta) \bigg ) \bigg ]  
 .\end{align}  
 In the limit $C_\gamma = 0$ $F_h$ vanishes, while $F_d$ can be calculated in the Newtonian limit (that is ignoring 2PM and higher effects):
 \begin{align}   
 \label{eq:LENS_Fd-newtonian}
F_N =
\bigg ( -\frac{i \nu}{2} \bigg ) ^{ i \nu/2}
\bigg ( {\theta_0 \over \theta_E} \bigg )^{i \nu} 
\Gamma \bigg (1 - { i \nu\over 2}  \bigg )
{}_1F_1\left(  {i \nu \over 2 }  ;1;  \frac{i \nu x_*^2}{2 }\right)
,  \end{align}   
where $\theta_0 \equiv b_0/D_l$,  
and 
$\nu \equiv {M\omega \over 2 \pi \mpl^2}  = 2  \omega R_s$. 
Note that the dependence on  the (infrared) IR regulator $\theta_0$ amounts to an irrelevant overall phase. 

Corrections to the Newtonian result can be determined perturbatively.
We will focus on the effects linear in $C_\gamma$. 
It is easy to show that the first correction to $F_d$ from helicity mixing appears at $\mathcal O(C_\gamma^2)$.\footnote{%
There is however a correction to $F_d$ depending on $\re C_g$.} 
On the other hand, corrections to $F_h$ start at the linear level. 
Neglecting 2PM corrections and terms quadratic in $C_\gamma$, the amplification matrix in the helicity basis takes the form
 \begin{align}\label{eq:F_Matrix_photon}
F \simeq  
F_N \begin{pmatrix}  1  &   { i     C_\gamma   \nu^3    x_*^2 \over   4  D_l^2 \theta_E^2 }   
{ {}_1F_1\left( 2 + \frac{ i\nu}{2}; 3; i \frac{\nu x_*^2}{2 }\right) 
\over {}_1F_1\left(  {i \nu \over 2 }  ;1;  \frac{i \nu x_*^2}{2}\right) } 
 \\ 
 { i     C_\gamma^*   \nu^3    x_*^2 \over   4  D_l^2 \theta_E^2   } 
 { {}_1F_1\left( 2 + \frac{ i\nu}{2}; 3; i \frac{\nu x_*^2}{2}\right) 
\over {}_1F_1\left(  {i \nu \over 2 }  ;1;  \frac{i \nu x_*^2}{2 }\right) }     & 1
  \end{pmatrix} 
  . \end{align}  
  This approximation assumes moreover ${\nu  |C_\gamma| \over b^2} \ll 1$, which is stronger than the EFT validity condition for $\nu \gg 1$.

\subsection{Gravitational wave lensing}

Much as for $J=1$, the $J=2$ helicity-conserving potentials in \cref{eq:POT_V0,eq:POT_V1} contain the GR contribution and, at 2PM order, the universal correction proportional to $\re C_g$. 
On the other hand, the helicity-violating potential has a distinct structure: 
it contains a piece proportional to $C_g$, but it also survives in the GR limit $C_g \to 0$. 
Calculating the Fourier transforms in \cref{eq:LENS_Lensing-potential} we obtain  
 \begin{align} 
 \label{eq:LENS_d-Delta-graviton}
 d_2(b)  &=  
   {  M   \over   2 \pi \mpl^2  }    \bigg [
\log \bigg (   {b \over b_0}  \bigg )   - {15 M  \over 128  \mpl^2  b  }    
 \bigg ( 1 + {1 \over 60 \omega^2  b^2 }  -  {3 \over 10 \omega^4  b^4 }    -  {3  \re C_g \over 5  b^4 }  \bigg )
 \bigg ] 
 , \nnl 
\Delta_2(b) &= 
 {   24  M   \over   \pi \mpl^2 b^4  }     
\bigg|  C_g +  { 1   \over  16 \omega^4 } 
  -  {875  M  \over 2048  \mpl^2    b } 
  \bigg [  C_g + {7  \over 80 \omega^4} \bigg ]   
\bigg |
 ,     \end{align}  
from which the eigenvalues of the lensing potential are obtained via the formula  
$\xi_2^\pm(\theta) =
d_2(D_l \theta ) \pm \Delta_2(D_l \theta)$. 
An interesting hierarchy emerges between the different corrections. While the leading helicity-violating contribution from the Riemann${}^3$ operator scales as $b^{-4}$, its helicity-conserving contribution first appears at 2PM order and scales as $b^{-5}$. Consequently, polarization-dependent observables can be sensitive to higher-dimensional gravitational interactions even when their effects on the conventional, helicity-conserving lensing potential are strongly suppressed.

\begin{figure}
    \centering
\includegraphics[width=0.48\linewidth]{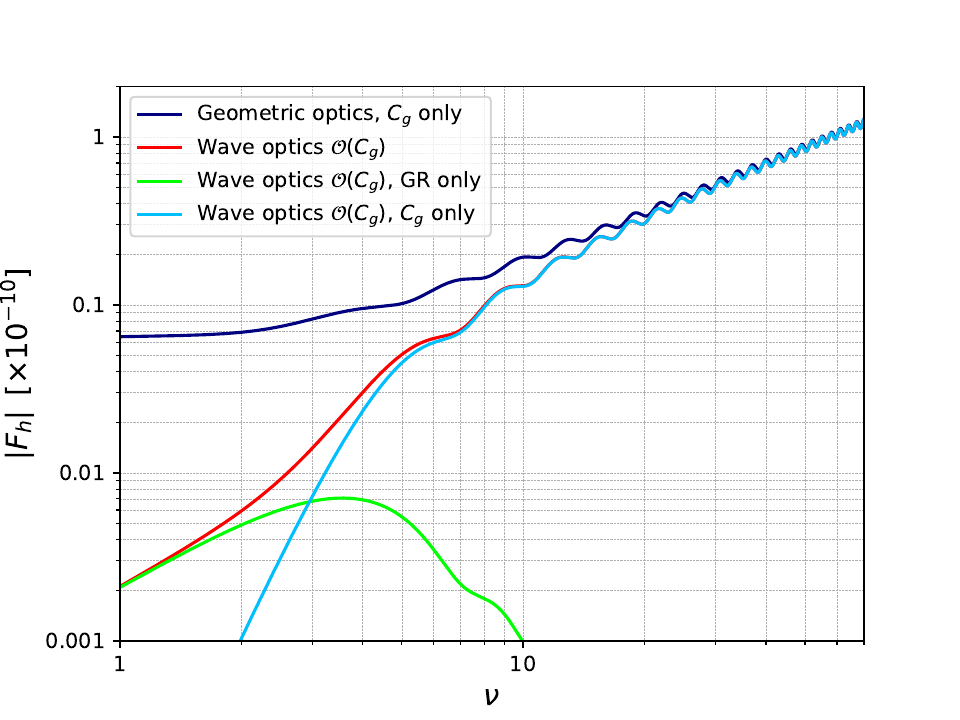}
\includegraphics[width=0.48\linewidth]{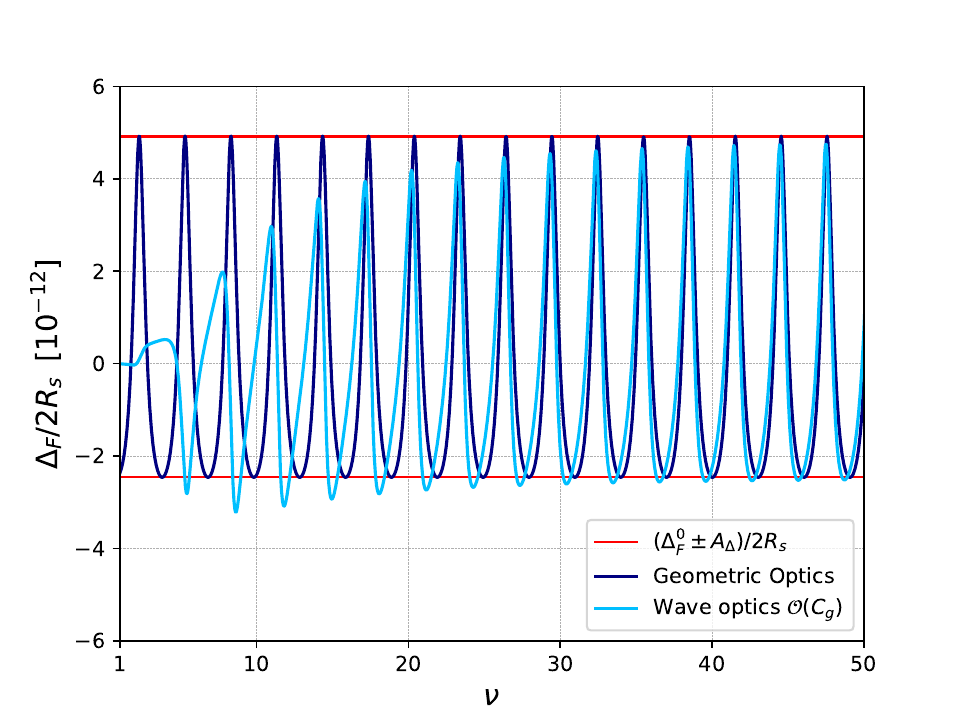}
\caption{{\bf Left:} 
Magnitude of $F_h$ for $J=2$, as a function of the dimensionless frequency $\nu$, for $M=10^4M_\odot$ and $l_g=10^4$~km, $\im C_g = 0$,  and the same input parameters $D_{l*}$ and $\theta_*$ as in \cref{fig:GO_vs_linearCgamma_abs}. 
The red curve represents the leading order in helicity breaking  analytic result in~\cref{eq:F_Matrix_graviton}. 
The light blue and green curves illustrate respectively  the $\cO(C_g)$ and pure GR contributions to that result.  The dark blue curve is the geometric-optics approximation in \cref{eq:LENS_F-geometric,eq:THETA_GO_g}.
{\bf Right:}
For the same parameters, the dimensionless phase difference $\Delta_F/2R_s$ defined in \cref{eq:Delta_F_pm_phase}. 
Here, we isolate the $C_g$-dependent contribution (light blue), neglecting the GR helicity-violating contribution,  
which becomes a good approximation for $\nu \gtrsim 5$ for these input parameters.
The dark blue curve uses the geometric optics approximation of $\Delta_F$ in \cref{eq:LENS_DeltaF-geo}. 
The red horizontal lines indicate the envelope of oscillations in the geometric-optics limit determined by \cref{eq:Delta_F_pm_phase_graviton,eq:LENS_DeltaF-midpoint-graviton}.
\label{fig:GO_vs_linearCg_abs} 
}  
\end{figure}

Just like for $J=1$,  the $\theta$ integrals in  \cref{eq:LENS_F-integrated} are finite, in spite of  
$\xi_2^\alpha(\theta)$ being singular at $\theta \to 0$.
In the eikonal limit $\omega b \gg 1$, $d_2$ is identical to $d_1$, however the two differ at 2PM at the level of $(\omega b)$-suppressed corrections. 
Helicity violation first contributes at order $b^{-4}$, and contains both a GR part and a part proportional to $C_g$.
The latter dominates when $|C_g| \gg \omega^{-4}$. 
The validity regime of the EFT is 
$b \gg l_g \equiv |C_g|^{1/4}$,
and the theory is not reliable for $b \lesssim l_g$~\cite{Camanho:2014apa}. 
As a consequence, the regime of $C_g$ domination is under control only in the eikonal limit.

Ignoring 2PM effects, the splitting of Einstein rings into polarization eigenstates at leading order in helicity violation is described by 
   \begin{align} 
\theta_{\pm} =     \theta_E   \bigg ( 
1  \mp  {96  \over D_l^4 \theta_E^4}    \bigg |   C_g +  { 1   \over  16 \omega^4 }   \bigg |  \bigg ) 
.     \end{align}    
For $\theta_* \neq 0$ the two images are split as 
\begin{align}\label{eq:THETA_GO_g}  
\theta_{\pm j}   =  \theta_j \mp 
{192    \theta_E^2     \big |   C_g +  { 1   \over  16 \omega^4 }   \big | \over 
D_l^4 \theta_j^3   \big [  2 \theta_E^2  +  \theta_*  \theta_j   \big ]  } 
. 
\end{align}  
The arrival time delay between the two polarizations is 
 \begin{align}  
\label{eq:LENS_Deltat-graviton}
\Delta t_j \simeq  & 
 - {d \over d \omega} \bigg ( 
  {  48 M   \over   \pi \mpl^2 D_l^4 \theta_j^4  }     
\omega  \bigg |    C_g +  { 1   \over  16 \omega^4 }   \bigg |  \bigg )
= \bigg \{ \begin{array}{cc}
  { 9  M   \over   \pi \mpl^2 D_l^4 \theta_j^4 \omega^4  }    & \quad |C_g| \ll \omega^{-4} 
  \\ 
  -   {  48 | C_g |  M   \over   \pi \mpl^2 D_l^4 \theta_j^4  }    &  \quad |C_g| \gg \omega^{-4} 
\end{array} 
.      \end{align}   
Once again, the time delay is parametrically of the order of the Schwarzschild radius of the lens for $|C_g|$ approaching the boundary of the EFT validity regime. 
For $\theta_j \simeq \theta_E$, and assuming $D_l \approx D_{*}$,  one obtains 
$|\Delta t| \simeq 
{48 | C_g | \over   R_s  D_{l*}^2}$.  
Solving this for $C_g$ we obtain 
 \begin{align} 
l_g \simeq  2 \times 10^5 \,\mathrm{km}
\left(\frac{|\Delta t|}{1\,\mathrm{ms}}\right)^{1/4}
\bigg ( { R_s \over 10^4 \mathrm{km}} \bigg )^{1/4}
\left(\frac{D_{l*}}{1\,\mathrm{AU}}\right)^{1/2}
 .\end{align} 
Assuming $M = 10^4 M_\odot$, $D_{l*} \sim {\rm AU}$, and experimental sensitivity to time delays of order milliseconds~\cite{Goyal:2023uvm}, one can probe $l_g \sim 10^5$~km. 
This particular example lies within the EFT validity regime, with $l_g/(D_l\theta_E) \sim 0.07$.  
Increasing the mass of the lens somewhat decreases the sensitivity to $l_g$, but moves it more comfortably into the EFT and geometric optics regimes. 
Furthermore, this example satisfies the $C_g$ domination condition $l_g \gg \omega^{-1}$ for characteristic LIGO and Einstein Telescope frequencies, though not for those of LISA. 

For $|C_g| \gg \omega^{-4}$, the oscillations of the polarization-dependent phase delay are described by \cref{eq:LENS_DeltaF-geo} with 
\begin{align}
\label{eq:Delta_F_pm_phase_graviton}
  \Delta t_1  \simeq &  
- {D_*^2 \over D_l^2}  {48  |C_g| r^2  \over D_{l*}^2 R_s }
,  \qquad 
A_{\Delta}   \simeq   
\Delta t_1  {   (2 + x_*^2) \over r^2} 
,  \end{align}
Unlike the photon case in \cref{eq:Delta_F_pm_phase_photon}, the amplitude of oscillations depends on $x_*$.  
Moreover, the midpoint of the oscillations is nonzero for $J=2$: 
 \begin{align}    
 \label{eq:LENS_DeltaF-midpoint-graviton}
  \Delta_F^0 \simeq 
 {D_*^2 \over D_l^2}  {48 |C_g| \over D_{l*}^2 R_s } 
.      \end{align}  
In the right panel of \cref{fig:GO_vs_linearCg_abs}, one can indeed observe that the oscillations are no longer symmetric around zero.
It is also worth noticing that the convergence to the geometric-optics limit is somewhat slower than for $J=1$.

Beyond the geometric-optics limit, the Newtonian limit of the helicity conserving  amplification factor $F_d$ is of course the same as for $J=1$, cf.~\cref{eq:LENS_Fd-newtonian}. 
On the other hand, the helicity violating factor $F_h$ is qualitatively different.  
Neglecting 2PM corrections and terms quadratic in helicity violation ($\Delta_2(b)$), the amplification matrix in the helicity basis takes the form
 \begin{align}\label{eq:F_Matrix_graviton}
F \simeq   
F_N \begin{pmatrix}  1  &    { i    \nu^5   x_*^4 \left(C_g+\frac{1}{16\omega^4}\right) \over   8  D_l^4  \theta_E^4  }   
{ {}_1F_1\left( 4 + \frac{ i\nu}{2}; 5; i \frac{\nu x_*^2}{2}\right) 
\over 
 {}_1F_1\left(  \frac{ i\nu}{2}; 1; i \frac{\nu x_*^2}{2}\right)  }
 \\ 
 { i   \nu^5  x_*^4 \left(C_g^*+\frac{1}{16\omega^4}\right) \over   8  D_l^4 \theta_E^4   }   
{ {}_1F_1\left( 4 + \frac{ i\nu}{2}; 5; i \frac{\nu x_*^2}{2}\right) 
\over 
 {}_1F_1\left(  \frac{ i\nu}{2}; 1; i \frac{\nu x_*^2}{2}\right)  }   & 1
  \end{pmatrix} 
  . \end{align}  
This approximation assumes moreover ${\nu  |C_g| \over b^4} \ll 1$, which is stronger than the EFT validity condition for $\nu \gg 1$.   
The results using the analytic expressions in \cref{eq:LENS_d-Delta-graviton} inserted in the integral \cref{eq:LENS_F-integrated} 
are illustrated in \cref{fig:LENS_lX-dependence,fig:GO_vs_linearCg_abs}.

Having discussed the beyond-GR contributions to the helicity-breaking sector, we now briefly turn to the helicity-conserving diffraction integral $F_d$. In this case, the only beyond-GR correction arises from $C_g$ at 2PM order and scales as $b^{-5}$, thus competing with the Born correction exhibiting the same impact-parameter dependence.
One might try to proceed as in the previous analysis by expanding the exponential for small $\re C_g$. However, the resulting integral is divergent~\cite{Garoffolo:2026tqm}, suggesting that the leading correction is not linear in $\re C_g$. The evaluation of the full diffraction integral, retaining all contributions to $d_2(b)$ up to order $b^{-5}$, is analytically challenging, while its numerical evaluation using \verb|GLoW| becomes problematic when all these corrections are included. Nevertheless, we can obtain an analytical estimate of the scaling of the leading correction with $\re C_g$,  assuming $\re C_g > 0$ for simplicity.

To this end, we consider the helicity-conserving part $d_2(b)$ of the lensing potential: 
$\omega\xi_2(b)=\omega d_2(b)=\nu\big[\log\big(\frac{x}{x_0}\big)+\frac{\zeta_g^5}{x^5}\big]$. 
Here, we have introduced the dimensionless variable $x=\theta/\theta_E$ and defined the characteristic scale associated with the $C_g$ Born contribution at 2PM order:
$ \zeta_g=\Big(\frac{9\pi R_s\re C_g}{32D_l^5\theta_E^5} \Big)^{1/5}$. 
The corresponding impact parameter scale 
$b_g \sim
\left(\nu R_s\operatorname{Re}C_g\right)^{1/5}$ should satisfy 
$b_g \gg R_s$, $b_g\gg l_g$, for the calculation to be under control in the EFT. 
We further assume $\nu \zeta_g^5\ll 1$. In this regime, the dominant contribution to the correction to $F_d$ originates from the region $x\sim \nu^{1/5}\zeta_g\ll 1$. To obtain a convergent integral, rather than evaluating $F_d$ directly, we consider the difference
\begin{equation}
\label{eq:INT_2PM_Cg_approx}
    \begin{split}
    F_d-F_d\big|_{C_g=0}&\simeq \frac{\nu}{i} e^{  {i\nu x_*^2 \over 2} }x_0^{i\nu}
    \int_{0}^{\infty} d x x^{1-i\nu}  
\bigg(e^{  -{i \nu \zeta_g^5 \over x^5  }   }-1\bigg)\\
&=-\frac{\zeta_g^{2-i\nu}}{ 5} (i\nu)^{\frac{7-i\nu}{5}}e^{  {i\nu x_*^2 \over 2} }x_0^{i\nu}\Gamma\bigg(\frac{i\nu-2}{5}\bigg)
   \end{split}
. \end{equation}
This result reveals the non-analytic dependence of the leading correction on $\re C_g$, with a characteristic scaling given by $\zeta_g^2\sim (\re C_g)^{2/5}$.\footnote{Note that this scaling may be modified by short-distance physics~\cite{Garoffolo:2026tqm}.} 
The contribution from the region $x\gg \nu^{1/5}\zeta_g$ can be neglected at leading order, since the exponential once expanded yields a correction of $\mathcal{O}(\re C_g)$, which is subleading with respect to the contribution in \cref{eq:INT_2PM_Cg_approx}.

\section{Conclusions and Outlook}
\label{sec:CON} 

In this paper, we have employed on-shell amplitude techniques to study gravitational lensing of massless waves in GR and beyond. 
We considered the scattering of massless particles of spin $J=0,1/2,1,3/2,2$ by a heavy spinless source, including the effects of higher-dimensional interactions that affect cubic vertices involving the graviton. 
Using factorization and unitarity, we calculated the relevant scattering amplitudes through one-loop order and extracted the corresponding long-range gravitational potentials via the Lippmann-Schwinger equation. 
We then used these potentials to study gravitational lensing in the wave-optics and geometric-optics regimes. 
The on-shell approach leads to potentials directly in the helicity basis, which simplifies the following lensing discussion compared to other (e.g.  partial waves) approaches. 

Particular attention was paid to helicity-violating effects. 
At the order considered in this work, helicity violation does not arise for massless neutrinos ($J=1/2$) and gravitinos  ($J=3/2$). 
In the former case, this reflects the absence of a local 3-point graviton–fermion interaction that could modify the gravitational dipole couplings of a massless spin-1/2 fermion.
In the latter case, a local helicity-violating operator can be constructed, but it breaks local supersymmetry, which is required for a consistent theory containing a massless gravitino.
For photons ($J=1$), helicity violation arises only in the presence of the non-minimal $RFF$ interaction in \cref{eq:INT_L-beyondGR}, whereas for gravitons ($J=2$) it is already present in GR and receives additional contributions from the $R^3$ operator in \cref{eq:INT_L-beyondGR}.
In both cases, helicity-violating contributions appear already at tree level (1PM) and receive one-loop (2PM) corrections. 
They translate into a matrix-valued gravitational lensing potential, leading to different amplification factors and arrival times for the two polarization eigenstates.
The different mass dimensions of $C_\gamma$ and $C_g$ lead to distinct impact-parameter dependence for electromagnetic and gravitational waves. 
Moreover, graviton lensing exhibits an additional frequency dependence due to the helicity-violating contribution already present in GR.
Since the EFT description requires impact parameters sufficiently larger than the length scale 
$l_X = |C_X|^{1 \over 2J}$, we have paid particular attention to the regime of validity of our lensing predictions.
We derived analytic expressions for the polarization-dependent time delays in the geometric-optics limit, as well as for perturbative corrections to the wave-optics amplification matrix. 
This provides a direct connection between higher-dimensional gravitational interactions and potentially observable lensing signatures.

A nonzero $\re C_g$ also induces a universal correction to the helicity-conserving long-range potential, independent of the spin of the scattered massless particle~\cite{Brandhuber:2019qpg} (except for $J=3/2$, where supersymmetry requires $C_g = 0$).
This correction first appears at 2PM, and is therefore additionally suppressed in the weak-field regime. 
Moreover, it affects both polarization eigenstates equally and must compete with the standard GR post-Minkowskian and beyond-eikonal corrections.

A detailed phenomenological analysis would be valuable to assess the sensitivity of current and future lensing observations to the Wilson coefficients $C_\gamma$ and $C_g$.  
Moreover, our approach can be readily generalized to include other higher-dimensional operators in the gravitational EFT.  
In particular, higher-dimensional operators modifying gravi-Compton amplitudes may contribute to the long-range potential through one-loop unitarity cuts.
More generally, on-shell amplitude techniques are a promising framework for studying modified theories of gravity without requiring explicitly constructing the corresponding black-hole solutions~\cite{Falkowski:2024yuy}.
Scalar-tensor theories featuring scalar–Gauss–Bonnet interactions would be interesting to study from this perspective. 
Another advantage of on-shell methods is their efficient treatment of spinning particles, using massive spinor-helicity variables and the associated little-group structures.
It would be interesting to generalize our results to include the spin of the massive lens. 
Such an extension would be relevant both in GR and beyond, as the effects of non-minimal interactions could combine with those of the lens angular momentum.

\section*{Acknowledgements}

We would like to thank Julio Parra-Martinez for useful discussions. 
The authors have received funding from the IN2P3 (CNRS) Master Project {\em On-shell techniques for forbidden nuclear decay}. 
NF was supported by CNRS IRL DMlab.   

\appendix

\section{Useful formulae} 
\label{app:MATH}

The momentum space potential $V(\boldsymbol{p}, \boldsymbol{q})$  can be Fourier-transformed to obtain the lensing potential $\psi(\boldsymbol{b})$ using the general expression~\cite{GelfandShilov1964}: 
  \begin{align}  
\label{eq:MATH_masterFourier}
 \int {d^d q \over (2 \pi)^d}   
 { e^{i \boldsymbol{q} \boldsymbol{x} } \over  |\boldsymbol{q}|^p }  =  
 {1 \over 2^p  \pi^{d/2}} 
 {\Gamma \big ( {d -  p \over 2} \big ) \over  \Gamma \big ({ p \over 2 } \big )  }
 {1 \over |\boldsymbol{x} |^{d- p}  } 
   ,  \end{align} 
where, for the lensing application,  $d= 2 - 2 \epsilon$.

Analytical evaluations of the diffraction integral rely on the Gaussian–Bessel integral~\cite{GradshteynRyzhik}: 
\begin{equation}
\label{eq:integral_Bessel_x^mu_e^betax^2}
    \int_0^\infty dx x^{\mu-1} e^{-\beta x^2}J_c(\gamma x)=\frac{\beta^{-\frac{\mu+c}{2}}\gamma^c}{2^{c+1}}\frac{\Gamma\big(\frac{\mu+c}{2}\big)}{\Gamma(1+c)}{}_{1}F_1\bigg(\frac{\mu+c}{2};1+c;-\frac{\gamma^2}{4\beta}\bigg)
, \end{equation}
which is valid for $\re \beta > 0$,  $\re (\mu + c) > 0$. 
Application to \cref{eq:LENS_F-integrated} requires giving $\omega$ a small positive imaginary part. 
Outside the convergence domain, the expression on the right-hand side can be defined by analytic continuation.

Another useful integral is:
\begin{equation}
\label{eq:INT_GAMMA}
    \int_0^\infty d x x^{\xi-1}  
\bigg(e^{  {- \mu x^p  }   }-1\bigg)=\frac{\mu^{-\xi/p}}{|p|}\Gamma\bigg(\frac{\xi}{p}\bigg)
\end{equation}
which converges if $Re\mu>0$, $-p<\re \xi <0$ if $p>0$ or $0<\re \xi<-p$ if $p<0$.

The scalar one-loop integrals with a discontinuity in the $t$ channel are defined as 
 \begin{align} 
 \label{eq:MI_ScalarIntegrals}
 I_\Box^{st} &\equiv  
\mu^{2\epsilon} \int {d^D k \over i (2 \pi)^D} {1 \over 
k^2 (k+ p_1)^2 (k+ p_1 + p_3)^2 [  (k- p_2)^2- M^2]}  
  , \nnl 
  I_\Box^{tu} &\equiv   
\mu^{2\epsilon} \int {d^D k \over i (2 \pi)^D} {1 \over 
k^2 (k+ p_1)^2 (k+ p_1 + p_3)^2 [  (k- p_4)^2- M^2]} 
   , \nnl 
   I_\triangleleft^t &\equiv  
\mu^{2\epsilon}   \int {d^D k \over i (2 \pi)^D} {1 \over k^2 (k+ p_2 + p_4)^2  [(k+ p_2)^2 - M^2]} 
    , \nnl 
    I_\triangleright^t  &\equiv   
 \mu^{2\epsilon}  \int {d^D  k \over i (2 \pi)^D} {1 \over k^2 (k+ p_1 + p_3)^2 (k+ p_1)^2} 
 , \nnl 
I_\circ^t & \equiv    
\mu^{2\epsilon} \int {d^D k \over i (2 \pi)^D} {1 \over k^2 (k+ p_1  + p_3)^2 } 
,   \end{align}  
where $D=4-2 \epsilon$.  
The $t$-channel discontinuities calculated in \cref{sec:POT} can be expressed as a linear combination of discontinuities of the above scalar integrals with rational coefficients.  
The full expressions for these integrals are well known. Here, however, we are interested only in the leading terms in the $1/M$ expansion.
At the order considered here, the contributions from the bubble ($I_\circ^t$) and massless triangle ($I_\triangleright^t$) integrals are subleading in the classical limit.
On the other hand, the box  
($I_\Box^{st}$,  $I_\Box^{tu}$) and the massive triangle ($I_\triangleleft^t$) integrals are relevant in the classical limit. 
We can rewrite these as $d$-dimensional integrals ($d=D-1$)
by  performing the $k_0$ integration using contour integration~\cite{Correia:2024jgr}. 
At leading order in the $1/M$ expansion the result simplifies as 
\begin{equation}
    \begin{split}
&I_\Box^{st}+I_\Box^{tu} \simeq \frac{I_0}{2M}
,\qquad I_\triangleleft^t \simeq -\frac{\tilde I_0}{4M}
    \end{split}
, \end{equation} 
where the $d$-dimensional master integrals $I_0$ and $\tilde I_0$ are defined in \cref{eq:PT_Master-I0}.

\section{Details of the one-loop potential calculation}
\label{app:ITER}

This appendix provides details of the subtraction of the iteration terms required to extract the classical one-loop potentials in \cref{sec:POT}.

\subsection{Auxiliary integrals}
\label{app:ITER-aux}

We focus on the iteration terms defined in \cref{eq:POT_Iteration}, and evaluate 
the auxiliary integrals $\Lambda_n$ and
$\tilde\Lambda_n$ defined in
\cref{eq:POT_Lambda_n-def}.
In our prescription for off-shell continuation, the intermediate massless momentum $l$  in \cref{eq:POT_IterationTerm} is still on-shell and obeys $l^0=|\boldsymbol l|$, 
while the integration includes configurations with 
$|\boldsymbol l|\neq\omega$.
Therefore the numerators of the $\Lambda_n$ and $\tilde\Lambda_n$ integrands take the form 
\begin{align}
&\langle 1| l  | 3 ]^n  = 
\bigg ( |\boldsymbol l| \langle 1| \sigma^0  | 3 ]
 - \boldsymbol{l}  \langle 1| \boldsymbol{\sigma} | 3 ]\bigg )^n
, \nnl 
&\langle 1|  \sigma^0 l   | 3 \rangle^n  =  
\bigg ( |\boldsymbol l| \langle 1 3 \rangle + \boldsymbol{l} \langle 1|  \sigma^0  \boldsymbol{\sigma}    | 3 \rangle \bigg ) ^n 
. \end{align}
To evaluate the integrals perturbatively in $\boldsymbol{q}^2$, we expand  
\begin{align}
\label{eq:l0_expansion}
|\boldsymbol l| = \omega
\left[1+\frac{\boldsymbol l^2-\omega^2}{2\omega^2}
-\frac{(\boldsymbol l^2-\omega^2)^2}{8\omega^4}
+\frac{(\boldsymbol l^2-\omega^2)^3}{16\omega^6}
+\cdots\right].
\end{align}
Plugging this expansion into the integrand of $\Lambda_n$ and performing the tensor reduction, to the accuracy required for the potentials in \cref{eq:POT_V1} we obtain
\begin{align}
\label{eq:summary_Lambda_n_integrals}
\Lambda_0 ={}& I_0,
\nnl
\Lambda_1 ={}&
-\frac{\boldsymbol q^2}{4\omega \big [ 1 - { \boldsymbol{q}^2 \over 4  \omega^2 } \big ] }I_0
-\frac{\boldsymbol{q}^2}{32\omega^3}
\left( 3 +\frac{55\boldsymbol{q}^2}{64 \omega^2}\right)\tilde I_0
+\mathcal O\!\left(\boldsymbol{q}^6 \tilde I_0\right),
\nnl
\Lambda_2 ={}&
\frac{\boldsymbol q^4}{8\omega^2\big [ 1 - { \boldsymbol{q}^2 \over 4  \omega^2 } \big ]^2}I_0
+\frac{35\boldsymbol{q}^4}{512 \omega^4}\tilde I_0
+\mathcal O(\boldsymbol{q}^6  \tilde I_0),
\nnl
\Lambda_3 ={}&
-\frac{\boldsymbol q^6}{16\omega^3 \big [ 1 - { \boldsymbol{q}^2 \over 4  \omega^2 } \big ]^3}I_0
+\mathcal O(\boldsymbol{q}^6  \tilde I_0),
\nnl
\Lambda_4 ={}&
\frac{\boldsymbol q^8}{32\omega^4 \big [ 1 - { \boldsymbol{q}^2 \over 4  \omega^2 } \big ]^4}I_0
+\mathcal O(\boldsymbol{q}^6  \tilde I_0).
\end{align}
Here the coefficients of $I_0$ are kept to all orders in $\boldsymbol{q}^2$, while the coefficients of $\tilde I_0$ have been expanded. 

It is interesting that the calculation can also be performed without expanding
$|\boldsymbol l|$ in powers of $\boldsymbol l^2-\omega^2$.
The resulting expressions involve the complete elliptic integrals of the first and second kinds: 
$K(x) \equiv \int_0^1 {dt \over \sqrt{ (1-t^2)(1-x^2 t^2)}}$,
$E(x)\equiv 
\int_0^{\pi/2}d\theta\,\sqrt{1-x^2 \sin^2\theta}$.
We find 
\begin{align}
\label{eq:Lambda12_iteration_allorders}
\Lambda_1 ={}&
-\frac1{4\omega} \frac{4 \omega^2 z  I_0+2\tilde I_0}
{1 - z }
+ {1 \over \pi\omega}  K(\sqrt z)\tilde I_0,\nnl
\Lambda_2 ={}&\frac{z}{2}
\frac{4 \omega^2 z  I_0+(1+z)\tilde I_0}
{(1 - z)^2 } 
+\left[\frac{2-z}{1-z}
-\frac4\pi\frac{E(\sqrt z)}{1-z}\right]\tilde I_0, \nnl 
\Lambda_3 ={}&  -\frac{z\omega}{4}\,
\frac{16\omega^2 z^2 I_0-(1-6z-3z^2)\tilde I_0}
     {(1-z)^3}     
\nnl &
-\,\omega\bigg[  \frac{3(4-5z+3z^2)}{2(1-z)^2} +\frac{5K(\sqrt z)}{\pi(1-z)}-\frac{(17-15z+8z^2)E(\sqrt z)}{\pi(1-z)^2}
 \bigg]\tilde I_0
 ,\nnl 
 \Lambda_4={}& 
 \frac{z^2\omega^2}{4}
\frac{32\omega^2 z^2 I_0
      -(1+z)(1-10z+z^2)\tilde I_0}
     {(1-z)^4}
      \nnl & 
     +\,\omega^2\bigg[ \frac{16-40z+53z^2-26z^3+5z^4}{(1-z)^3}-\frac{16}{15\pi}\frac{(51-103z+108z^2-32z^3)}{(1-z)^3}\,E(\sqrt z) 
       \nnl   & 
    + \frac{16}{15\pi}
  \frac{(21-25z+16z^2)}{(1-z)^2}\,K(\sqrt z)
 \bigg]\tilde I_0
, \end{align}
where
$z \equiv {\boldsymbol q^2 \over 4 \omega^2}$.
We have verified that the expansion of \cref{eq:Lambda12_iteration_allorders} in powers of 
$\boldsymbol q^2$ matches the result obtained via the expansion in \cref{eq:l0_expansion} up to $\cO(\boldsymbol q^8)$. 
In the above, the first terms on the right-hand side correspond to setting $|\boldsymbol{l}| = \omega$ in the numerator of $\Lambda_n$. 
This part, denoted below as $\Lambda_n^{(0)}$,  contains the highest-order pole $\sim (1-z)^{-n}$.
In the potential this will combine with the amplitude which contains the same pole, remarkably leaving a finite term for $z\to 1$ (when ignoring the remainder).
The remainder 
$\Lambda_n-\Lambda_n^{(0)}$ 
is essential for obtaining the universal potential in the eikonal limit for all spins.
It resums the contributions arising from the off-shell continuation of the iteration integrand.  
For $n \geq 2$, the resummation produces a pole $\sim (1-z)^{-n+1}$ multiplying a polynomial, $\sim (1-z)^{-n+2}$ multiplying $K(\sqrt{z})$ and $(1-z)^{-n+1}$ multiplying $E(\sqrt{z})$.

Substituting these identities into the helicity-conserving iteration
term in \cref{eq:POT_Iteration} shows that the coefficient of $I_0$
coincides with the box coefficient $c_\Box$ of
\cref{eq:POT_ci-Born}. 
Consequently, the IR divergent imaginary part of the one-loop amplitude cancels in $V^{(1)}=\cM^{(1)}-\mathcal I^{(1)}$, and the cancellation holds to all orders in $z$. 
The terms proportional to $\tilde I_0$ also contribute to this subtraction. 
For $J=1/2$ they lead to cancellation of the spurious pole at $z=1$ in $V^{(1)}$.
This cancellation takes place before expanding in $z$. 
Since $K(x)$ has a logarithmic branch-point singularity at $x=1$, the $J=1/2$ helicity-conserving potential is nonanalytic at $\boldsymbol{q}^2= 4 \omega^2$, but remains finite there.
For $J=1$, the leading double-pole contribution in the amplitude  cancels against the corresponding contribution from the iteration term. 
As a result, the potential is proportional to 
${\langle 1|\sigma^0|3]^2 \over 1-z}$, which is again finite at $z=1$ taking into account that 
$\langle 1|\sigma^0|3] \sim \sqrt{1-z}$. 
For $J=3/2$ and $J=2$ the leading $(1-z)^{-2J}$ poles in the amplitude also cancel against the iteration term thanks to the contributions with $|\boldsymbol{l}|=\omega$. 
As a result, the potential will be proportional to ${\langle 1|\sigma^0|3]^{2J} \over (1-z)^{2J-1}}\sim (1-z)^{1-J}$ which for $J=3/2,2$ still contains a residual singularity.
The resulting potentials, retaining all orders in $z$, are presented in \cref{eq:ONELOOP_ALLBORN} in the next subsection. 
We remark again that the uncanceled $z=1$ poles come strictly from the off-shell resummation of the expansion of $|\boldsymbol{l}|$.

For the helicity-violating iteration terms with $J=1,2$,
the only additional integrals needed are
\begin{align}
\label{eq:summary_tilde_Lambda_n_integrals}
\tilde\Lambda_2 ={}& 2\omega^2 I_0+\frac32\tilde I_0,
\nnl
\tilde\Lambda_4 ={}& 8\omega^4 I_0
+\left(\frac{35\omega^2}{4}-\frac{21\boldsymbol q^2}{16}\right)\tilde I_0.
\end{align}
These two expressions are exact in $\boldsymbol{q}^2$ at leading order in $1/M$.

\subsection{Helicity-conserving iteration terms}
\label{app:ITER-conserving}

We now evaluate the helicity-conserving iteration term in
\cref{eq:POT_Iteration} for $J=0,\frac12,1,\frac32,2$.
Inserting $\Lambda_n$ in \cref{eq:summary_Lambda_n_integrals} into \cref{eq:POT_Iteration}, the result is of the form  
\begin{align}
\label{eq:Summary_iteration_terms}
{\cal I}^{(1)}_{--} 
={M^3\over 2\mpl^4}
\left({\langle1|\sigma^0|3]\over 2\omega}\right)^{2J}
\left[\mathcal B_J(z)I_0+\mathcal T_J(z)\tilde I_0\right].
\end{align}
The coefficients multiplying $I_0$ are
\begin{align}
\label{eq:ITER_hc_box_coefficients}
\mathcal B_0(z)={}&16\omega^4,
\nnl
\mathcal B_{1/2}(z)={}&16\omega^4\,{1-z/2\over1-z},
\nnl
\mathcal B_1(z)={}&16\omega^4\,{1-z+z^2/2\over(1-z)^2},
\nnl
\mathcal B_{3/2}(z)={}&16\omega^4\,
{(1-z/2)(1-z+z^2)\over(1-z)^3},
\nnl
\mathcal B_2(z)={}&16\omega^4\,
{(1-z+z^2)^2+16\omega^4\re C_g\,z^4\over(1-z)^4}.
\end{align}
They coincide with the corresponding box coefficients $c_\Box$ in
\cref{eq:POT_ci-Born}. 
Therefore, the $I_0$ contributions to the iteration terms  cancel against the IR imaginary parts of the one-loop amplitudes, leading to a Hermitian potential at one loop.
The remaining contributions up to $\mathcal{O}(z^2)$ are
\begin{align}
\label{eq:ITER_hc_triangle_coefficients}
\mathcal T_0(z)={}&0,
\nnl
\mathcal T_{1/2}(z)={}&\omega^2\left(
3z+\frac{55}{16}z^2\right)+\mathcal{O}(z^3),
\nnl
\mathcal T_1(z)={}&\omega^2\left(
6z+\frac{45}{4}z^2\right)+\mathcal{O}(z^3),
\nnl
\mathcal T_{3/2}(z)={}&\omega^2\left(
9z+\frac{375}{16}z^2\right)+\mathcal{O}(z^3),
\nnl
\mathcal T_2(z)={}&\omega^2\left(
12z+40z^2\right)+\mathcal{O}(z^3).
\end{align}
In their unexpanded form, the $\tilde I_0$ contributions are essential for the cancellation of the spurious $z=1$  poles in the  potentials.
In $\mathcal T_2(z)$ the term proportional to $\re C_g$ enters at order $\mathcal{O}(z^3)$. 

\subsection{Helicity-violating iteration terms}
\label{app:ITER-flip}

For helicity-violating iteration terms, only $J=1,2$ contribute at the order considered here. 
Using \cref{eq:summary_tilde_Lambda_n_integrals}
in the general expression \cref{eq:POT_Iteration}, we find
\begin{align}
\label{eq:ITER_helicity_flipping}
\left.\mathcal I^{(1)}_{-+}\right|_{J=1}
={}&\frac{M^3 \omega^2C_\gamma\langle13\rangle^2}{\mpl^4}
\left(8\omega^2I_0+6\tilde I_0\right),
\nnl
\left.\mathcal I^{(1)}_{-+}\right|_{J=2}
={}&\frac{M^3\langle13\rangle^4}{2\mpl^4}
\left(1+16\omega^4 C_g\right)
\left[I_0+
\left(\frac{35}{32\omega^2}
-\frac{21\boldsymbol q^2}{128\omega^4}\right)\tilde I_0\right].
\end{align}
Once again, the $I_0$ terms cancel the corresponding box contributions to the
one-loop amplitudes.
Unlike in the helicity-conserving sector,
no spurious poles appear in these expressions, even at intermediate stages. 

\subsection{One-loop potential}
\label{app:ITER_1LOOPPOT}

Finally, it is useful to display the helicity-conserving potentials before
replacing $\langle1|p_2|3]$ by its frame-specific expression in
\cref{eq:FORM_SpinorContraction-Born}.
After subtracting the iteration terms from the one-loop amplitudes, the result can be written as
\begin{align}
\label{eq:summary_potentials_Born_hc_spinor}
V^{(1)}_{--}={}&
\frac{M^3\omega^2}{\mpl^4|\boldsymbol q|}
\left(\frac{\langle1|p_2|3]}{2M\omega}\right)^{2J}
\left[A_J(z)
-\frac{\re C_g\,\boldsymbol q^4}{32} \right]
+\mathcal O(|\boldsymbol q|^5),
\end{align}
where
\begin{align}
\label{eq:ITER_AJ}
A_0(z)={}&\frac{15}{32}-\frac{z}{32},
&
A_{1/2}(z)={}&\frac{15}{32}+\frac{z}{16}+\frac{9}{256}z^2,
\nnl
A_1(z)={}&\frac{15}{32}+\frac{z}{4}+\frac{11}{64}z^2,
&
A_{3/2}(z)={}&\frac{15}{32}+\frac{17}{32}z+\frac{129}{256}z^2,
\nnl
A_2(z)={}&\frac{15}{32}+\frac{29}{32}z+\frac{35}{32}z^2
.\end{align}
Implicitly, $C_g$ should be set to zero for $J=3/2$.
Upon using \cref{eq:FORM_SpinorContraction-Born} and expanding to
the stated order in $\boldsymbol q^2/\omega^2$, we recover the
diagonal entries of \cref{eq:POT_V1}.

For completeness, the helicity-violating results can be expressed in the same spinor conventions as
\begin{align}
\label{eq:summary_potentials_Born_hb_spinor}
\left.V^{(1)}_{-+}\right|_{J=1}&=
-\frac{C_\gamma M^3\omega^2\langle13\rangle^2}
{\mpl^4|\boldsymbol q|}
\left(\frac9{32}+\frac{5\boldsymbol q^2}{128\omega^2}\right),
\nnl
\left.V^{(1)}_{-+}\right|_{J=2}&=
-\frac{M^3\omega^2\langle13\rangle^4}
{\mpl^4|\boldsymbol q|}
\left[
C_g\left(\frac{25}{32}-\frac{15\boldsymbol q^2}{128\omega^2}\right)
+\frac{1}{\omega^4}
\left(\frac{35}{512}-\frac{21\boldsymbol q^2}{2048\omega^2}\right)
\right].
\end{align}
These expressions are exact in the Born expansion.

We also present the 2PM helicity-conserving potentials to all orders in $\boldsymbol{q}^{2}/4\omega^{2}$. 
To this end, we use the all-order expressions for 
$\Lambda_n$  in \cref{eq:Lambda12_iteration_allorders}. 
Substituting the spinor factors in \cref{eq:FORM_SpinorContraction-Born}, the general form for $J \geq 1/2$  is the following:
\begin{equation}\label{eq:ONELOOP_ALLBORN}
V_{--}^{(1)}=\frac{M^3\omega^2}{32 \mpl^4 |\mathbf{q}|}
{  P_J(z)+Q_J(z)E(\sqrt{z}) + R_J(z)K(\sqrt{z}) 
\over (1-z)^{J-1} }
\end{equation}
where $P_J(z)$, $Q_J(z)$ and $R_J(z)$ are polynomials in $z$ given by 
\begin{align}
P_{1/2}(z)&=
7-16\operatorname{Re}C_g\,\omega^4z^2
, \qquad 
Q_{1/2}(z)=0
,\qquad 
R_{1/2}(z)= \frac{16}{\pi}
\nnl[1em]
P_{1}(z)&=9z-17-16\operatorname{Re}C_g\,\omega^4(1-z)z^2
, \qquad 
Q_{1}(z)=\frac{32}{\pi}
,\qquad 
R_{1}(z)=\frac{32}{\pi} (1 -z ) 
\nnl[1em]
P_{3/2}(z)&=-3(27-40z+17z^2)
, \quad 
Q_{3/2}(z)=\frac{4(41-39z+8z^2)}{\pi}
,\quad 
R_{3/2}(z)=\frac{4 }{\pi}(1 -z ) (7-12z)
, \nnl[1em]
P_{2}(z)&=-273+668z-650z^2+244z^3-21z^4-64\operatorname{Re}C_g\,\omega^4(16-40z+53z^2-26z^3+5z^4), \nnl
    Q_{2}(z)&=\frac{16}{15\pi}\bigg[639-1252z+957z^2-248z^3+64\operatorname{Re}C_g\,\omega^4(51-103z+108z^2-32z^3)\bigg],\nnl
    R_{2}(z)&=-\frac{16 (1 -z )}{15\pi}\bigg[99-55z+4z^2+64\operatorname{Re}C_g\,\omega^4(21-25z+16z^2)\bigg]
. \end{align}
Expanding this in powers of $\boldsymbol{q}^{2}$, one recovers \cref{eq:POT_V1}. 
For $J=0$ the one-loop potential is that of \cref{eq:POT_V1} to all orders in $\boldsymbol{q}^{2}/4\omega^{2}$.
For $J\leq 1$ the potentials are finite, while for $J = 3/2, 2$ they contain singularities at $z=1$ proportional to $(1-z)^{1-J}$. 
In all cases, the leading singularities proportional to  $(1-z)^{-2J}$ in \cref{eq:POT_ci-Born} have canceled against the iteration terms.
Note that the $z=1$ singularities are sensitive to rational terms $\sim {1 \over (1- z)^n}$ omitted from our calculation~\cite{Bjerrum-Bohr:2025bqg}. 
Such rational terms do not contribute to the long-range potential when expanded in $z$, but they can affect the behavior near $z = 1$. 
Therefore, the all-order resummed result in \cref{eq:ONELOOP_ALLBORN} should be treated as the generating functional for the potential expanded in powers of $z$  for $z\ll 1$.

\bibliographystyle{JHEP} 
\bibliography{lensing}
\end{document}